\documentclass[11pt]{article}
\usepackage[margin=1in]{geometry}
\usepackage{amsmath,amsthm,bm,mathtools}
\usepackage{newtxtext}
\usepackage{newtxmath}

\usepackage{graphicx,booktabs,array}
\usepackage{natbib}
\usepackage{authblk}
\graphicspath{{figures/}}
\providecommand{\texorpdfstring}[2]{#1}
\renewcommand\paragraph[1]{\par\addvspace{4pt}\noindent{\itshape #1}\enspace\ignorespaces}

\theoremstyle{plain}
\newtheorem{theorem}{Theorem}
\newtheorem{lemma}{Lemma}
\newtheorem{corollary}{Corollary}
\newtheorem{proposition}{Proposition}
\theoremstyle{definition}
\newtheorem{condition}{Condition}
\newtheorem{remark}{Remark}
\newtheorem{algo}{Algorithm}

\newenvironment{proof}[1][]{\par\addvspace{6pt}\noindent\textit{Proof\if\relax\detokenize{#1}\relax\else\ #1\fi.}\enspace\ignorespaces}{\hfill$\square$\par\addvspace{6pt}}

\newcommand{\tbl}[2]{\caption{#1}#2}
\newenvironment{tabnote}{\par\smallskip\footnotesize}{\par}
\newenvironment{keywords}{\par\medskip\noindent\textit{Keywords:}\enspace\ignorespaces}{\par}

\newcommand{\PaperTitle}{Robust and safe prediction-assisted inference for Cox regression with right-censored data}
\newcommand{\method}{RSPA-Cox}
\newcommand{\E}{E}
\newcommand{\Var}{\operatorname{var}}
\newcommand{\Cov}{\operatorname{cov}}
\newcommand{\pr}{\operatorname{pr}}
\newcommand{\indep}{\mathrel{\perp\!\!\!\perp}}

\providecommand{\T}{}
\renewcommand{\T}{\top}
\newcommand{\cL}{\mathcal L}
\newcommand{\cU}{\mathcal U}
\newcommand{\cA}{\mathcal A}
\newcommand{\cP}{\mathcal P}

\newcommand{\Th}{\widehat T}
\newcommand{\Tt}{\widetilde T}
\newcommand{\phit}{\widetilde\phi}

\title{\PaperTitle}
\author[1]{Zian Zhuang}
\affil[1]{Department of Biostatistics, University of California, Los Angeles, 650 Charles E. Young Drive South, Los Angeles, California 90095, U.S.A. \texttt{zianzhuang@ucla.edu}}
\author[2]{Jiwei Zhao}
\affil[2]{Departments of Statistics and of Biostatistics \& Medical Informatics, University of Wisconsin--Madison, 1205 University Ave, Madison, Wisconsin 53706, U.S.A. \texttt{jiwei.zhao@wisc.edu}}
\author[3]{Gang Li}
\affil[3]{Department of Biostatistics, University of California, Los Angeles, 650 Charles E. Young Drive South, Los Angeles, California 90095, U.S.A. \texttt{vli@ucla.edu}}
\date{}

\begin{document}
\maketitle

\begin{abstract}
\noindent
We consider semi-supervised survival regression, in which right-censored outcomes are available only for a subset of subjects (the labelled sample), whereas potentially biased event-time predictions from large language models or other black-box predictors are available for all subjects. We seek to leverage these predictions to improve the efficiency of labelled-only survival regression while allowing for model misspecification. Developing prediction-assisted inference for Cox regression presents distinct challenges, as the conventional partial-likelihood estimator under model misspecification targets a parameter that depends on the censoring distribution and the duration of follow-up. We therefore adopt a censoring-independent Cox projection over a prespecified time window, which coincides with the true Cox regression coefficient under correct model specification. Drawing on the key ideas of safe and adaptive data aggregation, we develop robust and safe prediction-assisted Cox regression. The proposed estimator augments an inverse probability of censoring weighted partial-likelihood score with labelled--unlabelled contrasts of ordinary partial-likelihood scores based on predicted event times. We establish asymptotic normality and inference, together with efficiency dominance over labelled-only estimation, regardless of prediction quality. We further characterise the sources of efficiency gains in relation to model misspecification and auxiliary prognostic information. Simulation studies demonstrate satisfactory estimation accuracy and confidence interval coverage with moderate labelled sample sizes, and show that the proposed method can yield substantial efficiency gains when informative auxiliary predictions are available. A proof-of-concept analysis of mortality data from the National Health and Nutrition Examination Survey further illustrates the potential of leveraging predictions from large language models to improve statistical efficiency in survival regression.
\end{abstract}


\section{Introduction}
\label{sec:introduction}

\noindent
Modern biomedical data resources, including electronic health records (EHRs) and large-scale cohort studies, offer unprecedented opportunities for investigating disease incidence, progression, and mortality. Although these resources provide rich covariate information on large populations, reliable outcome ascertainment often poses substantial challenges owing to incomplete or inaccurate information, the cost and effort required for outcome adjudication, and the time needed for outcomes to accrue. These challenges are particularly pronounced for time-to-event outcomes, for which both event occurrence and timing must be accurately ascertained. In EHR databases, diagnostic codes and disease mentions in clinical notes are often imperfect proxies for disease occurrence and onset, and reliable outcome ascertainment may require labour-intensive manual chart review \citep{hou2023survival,liang2022event,ahuja2023scornet}. In large-scale cohort studies, including those linked to EHRs, systematic outcome adjudication can be resource-intensive, and different sources of outcome information may yield substantially different case definitions \citep{whitlock2024icd}. Consequently, researchers often have access to a relatively small labelled sample with reliably ascertained survival outcomes and a much larger unlabelled sample with rich covariate information but without reliable survival outcomes, naturally giving rise to a semi-supervised setting.

Semi-supervised learning exploits abundant unlabelled data
alongside limited labelled data to improve prediction and
statistical inference. Initially developed primarily for
classification and prediction
\citep{chapelle2006semi,zhu2009introduction,van2020survey},
semi-supervised learning has increasingly been studied as
a means of improving statistical efficiency in estimation
and inference
\citep{zhang2019semisupervised,chakrabortty2018efficient,azriel2022semi}.
Despite this extensive literature, methodological developments
for time-to-event outcomes remain relatively limited.
Existing work has addressed survival prediction and event-time
annotation
\citep{liang2022event,nateghi2022predicting,sun2026deep},
estimation of marginal survival functions
\citep{ahuja2023scornet,wang2023seeds},
and statistical inference for survival regression parameters.
Regarding the latter, which is the focus of this paper,
much of the existing work has considered settings where
auxiliary outcome information, such as error-prone event
times or event indicators, is available. Some approaches
require specific assumptions about how the error-prone
outcomes relate to the true outcomes
\citep{oh2018considerations,meier2003discrete,gravel2018validation,hou2023survival},
whereas others allow greater flexibility through calibration
or augmentation strategies
\citep{oh2021raking,zhou2026semisupervised,hait2026validation}.
These regression inference methods have generally been
developed under correct specification of the target survival
regression model. In practice, however, conventional outcome
surrogates may not be readily available, and their relationship
with the true outcomes may be difficult to characterise.
Moreover, investigators often use survival regression models
to obtain parsimonious summaries of covariate--survival
associations, even when the underlying relationships are
more complex than those specified by the working model.
Meanwhile, modern biomedical data resources contain rich
auxiliary information, including medical images,
high-dimensional clinical measurements and unstructured
clinical records, which may be predictive of survival but
is not necessarily intended for inclusion in the target
regression model. These considerations motivate the
development of methods that can exploit diverse sources
of auxiliary information to improve statistical efficiency
without altering the scientific regression question or
requiring correct specification of the survival regression
model.

Recent advances in artificial intelligence, particularly
large language models (LLMs), offer new opportunities for
addressing this problem by enabling inexpensive, large-scale
outcome prediction from diverse sources of structured and
unstructured information, even in the absence of conventional
outcome surrogates
\citep{jiang2023nyutron,chen2026llmsurvival,zambranochaves2026llm}.
Such predictions provide a convenient means of incorporating
rich auxiliary information into statistical inference.
However, they may be systematically biased, poorly calibrated
and of unknown quality, and need not satisfy the assumptions
on the surrogate mechanism required by some existing survival
regression methods
\citep{oh2018considerations,hou2023survival}.
A rapidly growing literature on prediction-assisted inference
has developed methods that combine black-box predictions
with reliably ascertained outcomes to improve statistical
efficiency while maintaining inferential validity, with
increasing flexibility in the construction, incorporation
and aggregation of predictions
\citep{angelopoulos2023prediction,angelopoulos2024ppiplus,miao2025assumption,zrnic2024cross,fisch2024stratified,miao2024task,ji2026predictions,shan2026sada}.
Recent work has begun to explore the potential of these
ideas for time-to-event outcomes.
For instance, \citet{tran2026survivalppct} demonstrated
the potential of leveraging prognostic predictions to
improve the efficiency of treatment effect estimation in
clinical trials with survival outcomes, although the
investigation focused on empirical performance without
establishing formal theoretical guarantees for estimation
and inference.
\citet{ghosh2025weighted} developed a flexible weighted
survival regression framework applicable to different
classes of survival regression models, including Cox
proportional hazards and additive hazards models,
accommodating arbitrary external predictions and allowing
for regression model misspecification in its asymptotic
theory. Under model misspecification, however, the resulting
regression estimand may depend on the prediction-based
weights, and the method does not explicitly guarantee
against efficiency loss relative to conventional estimation.
Given that the quality and inferential usefulness of
black-box predictions are generally unknown in advance,
it would be desirable to develop a prediction-assisted
survival regression framework that preserves a scientifically
meaningful regression estimand, provides valid inference
under regression model misspecification, and adaptively
exploits informative predictions while protecting against
asymptotic efficiency loss.

In this paper, we develop robust and safe prediction-assisted Cox regression, \method{}, for right-censored outcomes under a potentially misspecified working Cox model. The proposed method is robust in that it targets a well-defined projection onto the working Cox model in the absence of censoring and provides valid inference for this target even under model misspecification. It is safe in that it exploits informative auxiliary predictions to improve statistical efficiency while guaranteeing no increase in asymptotic variance relative to labelled-only estimation, regardless of prediction quality. Our methodological development draws on the key ideas of Safe and Adaptive Data Aggregation (SADA) \citep{shan2026sada}, a general framework developed for conventional regression settings with uncensored outcomes, including linear and generalised linear models. Its central idea is to augment labelled-only estimating equations with prediction-based contrasts between labelled and unlabelled samples using adaptively estimated matrix weights. Particularly appealing is its ability to jointly exploit multiple, potentially dependent black-box predictions of unknown quality while maintaining robustness to regression model misspecification and guaranteeing asymptotic efficiency dominance over labelled-only estimation. Developing an analogous framework for survival regression, however, presents distinct methodological and theoretical challenges concerning the choice of regression estimand under model misspecification, the need to account for censoring in estimation and inference, and the dependence among score contributions induced by empirical risk sets. Addressing these challenges while preserving the desirable properties of the original framework constitutes the main thrust of our methodological development. Our main contributions are as follows.

\begin{enumerate}
\item We identify the choice of regression estimand as a key
methodological consideration in developing prediction-assisted
inference for potentially misspecified Cox regression
(Section~\ref{subsec:estimand-working}).
Unlike in conventional regression settings with uncensored
outcomes, the population target of the ordinary Cox
partial-likelihood score under model misspecification generally
depends on the censoring distribution and the duration of
follow-up. We therefore adopt a censoring-independent Cox
projection from the survival literature
\citep{xu2000estimating,boyd2012estimation}, defined over a
prespecified time window $[0,\tau]$ in the absence of censoring.
This estimand coincides with the true Cox regression coefficient
under correct model specification and otherwise provides a
well-defined and practically useful regression summary,
facilitating comparisons across studies of the same underlying
population with different censoring mechanisms and follow-up
durations over a common prespecified time window.

\item We develop a prediction-assisted estimation framework for the selected regression estimand (Section~\ref{subsec:augmented-working}). To consistently estimate the censoring-independent Cox
projection under potential model misspecification, we adopt
an inverse probability of censoring weighted (IPCW)
partial-likelihood score
\citep{robins2000correcting,xu2000estimating,boyd2012estimation}
rather than the conventional Cox partial-likelihood score. We augment this labelled-only score with labelled--unlabelled contrasts of ordinary Cox partial-likelihood scores evaluated using one or more sets of black-box predicted event times, which are not subject to censoring and therefore require no censoring adjustment. This construction accommodates potentially biased, poorly calibrated, and mutually dependent predictions without imposing structural assumptions on their relationship with the true outcomes or altering the target estimand. Conventional surrogate outcome information, when available, can also be incorporated as input to LLMs or other prediction models, enabling the integration of diverse sources of auxiliary information within a unified estimation framework.

\item We establish the asymptotic properties of the proposed
estimator and characterise its efficiency gains
(Sections~\ref{subsec:theory-working} and \ref{subsec:gain}).
Our theoretical development accounts for the dependence
among score contributions arising from empirical risk sets
and estimated censoring weights, including the first-order
effect of estimating the censoring survival function on
the asymptotic distribution. We show that adaptive
aggregation of multiple predictions through estimated
matrix weights can improve statistical efficiency while
guaranteeing no increase in asymptotic variance relative
to labelled-only estimation for any linear combination
of the regression coefficients, regardless of prediction
quality or correct specification of the Cox model.
We further provide a survival-specific characterisation
of the two sources of efficiency gains identified in
conventional semi-supervised regression: departures from
the working regression model and additional prognostic
information beyond the covariates of interest.
Specifically, we characterise these mechanisms in terms
of the underlying conditional hazards, establish upper
bounds on the achievable efficiency gains, and clarify
the role of censoring in their interpretation.
\end{enumerate}

Finally, our simulation studies demonstrate that the proposed method provides accurate estimation under both correct and incorrect model specification, achieves satisfactory confidence interval coverage with moderate labelled sample sizes, and can yield substantial efficiency gains when informative auxiliary predictions are available. We further demonstrate the potential of the proposed method through a proof-of-concept analysis of mortality data from the National Health and Nutrition Examination Survey (NHANES). By artificially masking a subset of outcome labels, we create a semi-supervised setting while retaining the full labelled data as a benchmark for evaluating estimation accuracy and efficiency. Using LLM-generated survival predictions based on different sources of auxiliary information, including artificially constructed outcome surrogates with varying degrees of informativeness, we illustrate how informative auxiliary predictions can lead to substantial efficiency gains in survival regression.

\section{Prediction-assisted Cox regression}
\label{sec:working}

\subsection{\texorpdfstring{Data structure and working model}{Data structure and working model}}
\label{subsec:data}

\noindent
Let $T>0$ denote the event time of interest, $C>0$ the censoring time, $\widetilde{T}=\min(T,C)$ the observed follow-up time, and $\Delta=I(T\leq C)$ the event indicator. Let $X\in\mathbb{R}^p$ denote the target covariates that define the regression question of scientific interest, and let $Z$ denote additional information that may be predictive of $T$ but is not included in the target regression model. The auxiliary information $Z$ may be high-dimensional or unstructured, such as clinical measurements, medical images or text records, and is used only through the prediction rules introduced below.

We observe a labelled sample $\cL=\{1,\ldots,n\}$ with right-censored survival outcomes and an unlabelled sample $\cU=\{n+1,\ldots,N\}$ of size $m=N-n$ without them. We assume that $(X_i,Z_i,T_i,C_i)$, $i\in\mathcal{L}\cup\mathcal{U}$, are independent and identically distributed as $(X,Z,T,C)$, so that the labelled and unlabelled samples are drawn from a common population, with only the event and censoring times missing in $\cU$.  We further assume that $C$ is independent of $T$ given $X$, and write $G(t\mid x)=\pr(C\geq t\mid X=x)$ for the conditional censoring survival function. Our prediction-assisted estimation and inference procedure does not require additional independence assumptions involving the auxiliary information $Z$.

Consider the working Cox regression model for $T$ given $X$,
\begin{equation}
\label{eq:cox-model}
\lambda(t\mid X)=\lambda_0(t)\exp(X^\top\beta),
\end{equation}
where $\lambda_0(t)$ is an unspecified baseline hazard function. We allow this model to be misspecified. When the model is correctly specified, we denote its true regression coefficient by $\beta^*$. Under model misspecification, an appropriate regression estimand needs to be carefully defined, as discussed next in Section~\ref{subsec:estimand-working}.

\subsection{Target estimand}
\label{subsec:estimand-working}

\noindent
It is well established that, under misspecification of the
working Cox model \eqref{eq:cox-model}, the conventional partial-likelihood
estimator generally converges to a parameter that depends on
the censoring distribution and the duration of follow-up
\citep{struthers1986,linwei1989,xu2000estimating,boyd2012estimation}.
Although valid inference for this limiting parameter can be
obtained using a sandwich variance estimator \citep{linwei1989},
its dependence on the observation scheme raises an important
question about the choice of regression estimand.
To motivate our choice of estimand for prediction-assisted
inference, we briefly review how censoring enters the
population estimating equation underlying conventional
Cox partial-likelihood estimation.

For $i\in\cL$, let $N_i(t)=I(\Tt_i\leq t,\Delta_i=1)$ and
$Y_i(t)=I(\Tt_i\geq t)$ denote the observed counting process and
at-risk process for subject $i$, respectively.
For any nonempty subset $\cA\subseteq\cL$, define the empirical
risk-set moments and the corresponding weighted covariate
average as
\begin{equation}
S_\cA^{(r)}(\beta,t)
=
\frac{1}{|\cA|}
\sum_{j\in\cA}
Y_j(t)\exp(X_j^\T\beta)X_j^{\otimes r},
\qquad
\overline X_\cA(\beta,t)
=
\frac{S_\cA^{(1)}(\beta,t)}
     {S_\cA^{(0)}(\beta,t)},
\label{eq:risk-set-moments}
\end{equation}
where $r=0,1,2$, with $X^{\otimes 0}=1$,
$X^{\otimes 1}=X$ and $X^{\otimes 2}=XX^\T$.
The conventional Cox partial-likelihood estimator
$\widehat\beta_\cL^{\mathrm{PL}}$ solves the estimating equation
\begin{equation}
U_\cL^{\mathrm{PL}}(\beta)
=
\frac{1}{n}\sum_{i\in\cL}
\int_0^\infty
\big\{X_i-\overline X_\cL(\beta,t)\big\}\,dN_i(t)
=0,
\label{eq:pl-score}
\end{equation}
where $U_\cL^{\mathrm{PL}}(\beta)$ is the normalised
partial-likelihood score \citep{cox1972}.

Let $s^{(r)}(\beta,t)$ and $e(\beta,t)$ denote the population
counterparts of $S_\cA^{(r)}(\beta,t)$ and
$\overline X_\cA(\beta,t)$, respectively, given by
\[
s^{(r)}(\beta,t)
=
E\{Y(t)\exp(X^\T\beta)X^{\otimes r}\},
\qquad
e(\beta,t)
=
\frac{s^{(1)}(\beta,t)}{s^{(0)}(\beta,t)}.
\]
Let $N^T(t)=I(T\leq t)$ and $Y^T(t)=I(T\geq t)$ denote
the counting and at-risk processes in the absence of
censoring, respectively.
Under standard regularity conditions,
$\widehat\beta_\cL^{\mathrm{PL}}$ converges in probability
to the solution of the population estimating equation
\begin{equation}
\Psi_{\mathrm{PL}}(\beta)
=
E\left[
\int_0^\infty
G(t\mid X)\{X-e(\beta,t)\}\,dN^T(t)
\right]
=0.
\label{eq:pl-limit}
\end{equation}
Using the conditional hazard function $\lambda(t\mid X)$,
we can express the population score as
\[
\Psi_{\mathrm{PL}}(\beta)
=
\int_0^\infty
E\left[
G(t\mid X)\pr(T\geq t\mid X)
\{X-e(\beta,t)\}\lambda(t\mid X)
\right]\,dt.
\]
When the working Cox model is correctly specified,
$\lambda(t\mid X)=\lambda_0(t)\exp(X^\T\beta^*)$.
Substituting this expression into the population score
and evaluating it at $\beta^*$ yields
\[
\Psi_{\mathrm{PL}}(\beta^*)
=
\int_0^\infty
\left\{
s^{(1)}(\beta^*,t)
-
e(\beta^*,t)s^{(0)}(\beta^*,t)
\right\}\lambda_0(t)\,dt
=0,
\]
since the integrand vanishes at each time point by the
definition of $e(\beta,t)$. Thus, under correct model specification,
the solution to the population estimating equation is
$\beta^*$, irrespective of the censoring distribution,
provided the solution is unique.
Under model misspecification, however, the true conditional
hazard does not admit the working Cox representation,
and this cancellation is no longer guaranteed.
Consequently, the solution generally depends on the
censoring distribution through both the event weight
$G(t\mid X)$ and the risk-set average $e(\beta,t)$.

Following \citet{xu2000estimating,boyd2012estimation},
we instead target the population Cox projection in the
absence of censoring over a prespecified time window
$[0,\tau]$. The horizon $\tau$ should be chosen to reflect
the period over which the covariate--survival associations
are of scientific or clinical interest, while allowing for
reliable estimation given the available follow-up.
Define the uncensored-data population risk-set moments
and the corresponding weighted covariate average as
\begin{equation}
s^{T,(r)}(\beta,t)
=
E\{Y^T(t)\exp(X^\T\beta)X^{\otimes r}\},
\qquad
e^T(\beta,t)
=
\frac{s^{T,(1)}(\beta,t)}{s^{T,(0)}(\beta,t)}.
\label{eq:uncensored-risk-set-moments}
\end{equation}
The target regression parameter $\beta_\tau^*$ is defined
as the solution to
\begin{equation}
\Psi_\tau(\beta)
=
E\left[
\int_0^\tau
\{X-e^T(\beta,t)\}\,dN^T(t)
\right]
=0.
\label{eq:target-estimand}
\end{equation}
Equivalently, $\beta_\tau^*$ is the population limit of the
conventional Cox partial-likelihood estimator in a
hypothetical study in which all subjects are followed until
the event of interest or time $\tau$, without other censoring.

The estimand $\beta_\tau^*$ depends only on the joint
distribution of $(T,X)$ and the prespecified horizon $\tau$,
and is thus independent of the censoring distribution and
the choice of auxiliary information or prediction rules.
When the working Cox model is correctly specified over
$[0,\tau]$, $\beta_\tau^*=\beta^*$ and the regression
coefficients retain their usual log hazard ratio interpretation.
When the covariate effects vary over time, the exponentiated
coefficients may be interpreted as average hazard ratios
over $[0,\tau]$ \citep{xu2000estimating,boyd2012estimation}.
Under other forms of model misspecification, such as the
omission of important prognostic covariates or incorrect
functional forms of covariate effects, the individual
coefficients may not admit a direct hazard ratio interpretation.
The practical utility of the estimand in such settings lies
in providing a well-defined and parsimonious regression
summary of potentially complex covariate--survival associations.
Its independence from the censoring distribution also
facilitates comparisons across studies of the same underlying
population with different censoring mechanisms and follow-up
durations over a common time window.

\subsection{Prediction-assisted estimation}
\label{subsec:augmented-working}

\noindent
Our estimation procedure augments a labelled-only IPCW
score for $\beta_\tau^*$ with contrasts of auxiliary Cox
scores constructed from black-box predictions of event
times in the labelled and unlabelled samples.
Unlike the labelled-only score, which requires censoring
adjustment to target the selected estimand, the auxiliary
scores are constructed by treating the predicted event
times as uncensored and therefore require no censoring
adjustment.

\medskip
\noindent\textit{Labelled-only estimation.}
To estimate $\beta_\tau^*$ from the right-censored labelled
sample, we adopt the inverse probability of censoring
weighted (IPCW) approach to Cox regression
\citep{robins2000correcting,xu2000estimating,boyd2012estimation}.
Following \citet{robins2000correcting} and
\citet{boyd2012estimation}, we account for
covariate-dependent censoring by weighting both the observed
event contributions and the empirical risk sets.
Let $\widehat G(t\mid x)$ be a left-continuous estimator of
the conditional censoring survival function $G(t\mid x)$
based on the labelled sample, and define
$\widehat w_i(t)=1/\widehat G(t\mid X_i)$.
For any nonempty subset $\cA\subseteq\cL$, define the
IPCW counterparts of the empirical risk-set quantities
in \eqref{eq:risk-set-moments} as
\begin{equation}
S_\cA^{w,(r)}(\beta,t)
=
\frac{1}{|\cA|}
\sum_{j\in\cA}
\widehat w_j(t)Y_j(t)
\exp(X_j^\T\beta)X_j^{\otimes r},
\qquad
\overline X_\cA^w(\beta,t)
=
\frac{S_\cA^{w,(1)}(\beta,t)}
     {S_\cA^{w,(0)}(\beta,t)},
\label{eq:ipcw-risk-set-moments}
\end{equation}
for $r=0,1,2$.
The labelled-only estimator $\widehat\beta_\cL$ of
$\beta_\tau^*$ solves the IPCW estimating equation
\begin{equation}
U_\cL(\beta)
=
\frac{1}{n}\sum_{i\in\cL}
\int_0^\tau
\widehat w_i(t)
\big\{X_i-\overline X_\cL^w(\beta,t)\big\}
\,dN_i(t)
=0.
\label{eq:ipcw-score}
\end{equation}

The conditional censoring survival function $G(t\mid X)$
may be estimated using, for example, a Cox regression model
for the censoring time given $X$ \citep{robins2000correcting}.
When $C$ is independent of $(T,X)$, $G(t\mid X)$ reduces
to $G(t)$ and can be estimated using the reverse
Kaplan--Meier estimator. 

Under appropriate regularity conditions, the IPCW estimator
$\widehat\beta_\cL$ is consistent for $\beta_\tau^*$ whether
or not the working Cox model is correctly specified
(Supplementary Material, Lemma~\ref{lem:identification}).

\medskip
\noindent\textit{Prediction-assisted augmentation.}
To improve estimation efficiency, we seek to exploit
auxiliary predictions of event times available for both
labelled and unlabelled subjects. Suppose that $K$
prediction rules are available, with the $k$th rule
mapping the information $(X_i,Z_i)$ to a predicted event time
$\widehat T_{ki}=h_k(X_i,Z_i)$, $k=1,\ldots,K$.
The prediction rules $h_1,\ldots,h_K$ are treated as fixed
functions relative to the analysis samples, as is the case
with pretrained LLMs or prediction models trained on
independent data. The predictions may be biased, poorly
calibrated and mutually dependent, and no structural
assumptions are imposed on their relationship with the
true event times. 
The data used in our estimation
procedure thus consist of
\[
\begin{cases}
(X_i,\Tt_i,\Delta_i,\widehat T_{1i},\ldots,\widehat T_{Ki}),
& i\in\cL,\\
(X_i,\widehat T_{1i},\ldots,\widehat T_{Ki}),
& i\in\cU.
\end{cases}
\]

For each prediction rule, we construct auxiliary Cox scores
using the predicted event times in the labelled and unlabelled
samples separately. In constructing these scores, we treat
the predicted event times as uncensored, regardless of the
availability or censoring status of the actual event times.
Thus, unlike the labelled-only IPCW score, the auxiliary
scores involve neither censoring indicators nor inverse
probability of censoring weights.
For the $k$th prediction rule, define the prediction-based
counting and at-risk processes as
$N_{ki}^{\mathrm{pred}}(t)=I(\widehat T_{ki}\leq t)$ and
$Y_{ki}^{\mathrm{pred}}(t)=I(\widehat T_{ki}\geq t)$.
For any nonempty subset $\cA\subseteq\cL\cup\cU$, define
$S_{k,\cA}^{\mathrm{pred},(r)}(\beta,t)$ and
$\overline X_{k,\cA}^{\mathrm{pred}}(\beta,t)$
as in \eqref{eq:risk-set-moments}, with $Y_j(t)$ replaced
by $Y_{kj}^{\mathrm{pred}}(t)$. The auxiliary Cox score
for the $k$th prediction rule is
\begin{equation}
U_{k,\cA}^{\mathrm{pred}}(\beta)
=
\frac{1}{|\cA|}
\sum_{i\in\cA}
\int_0^\tau
\big\{X_i-\overline X_{k,\cA}^{\mathrm{pred}}(\beta,t)\big\}
\,dN_{ki}^{\mathrm{pred}}(t).
\label{eq:auxiliary-score}
\end{equation}
The auxiliary scores retain the same target covariates $X$
and time horizon $\tau$ as the labelled-only IPCW score,
with the additional information $Z$ entering only through
the predicted event times.

To jointly incorporate multiple predictions, let
$U_\cA^{\mathrm{pred}}(\beta)
=\{U_{1,\cA}^{\mathrm{pred}}(\beta)^\T,\ldots,
U_{K,\cA}^{\mathrm{pred}}(\beta)^\T\}^\T
\in\mathbb{R}^{Kp}$,
and let $W=(W_1^\T,\ldots,W_K^\T)^\T
\in\mathbb{R}^{Kp\times p}$, where each $W_k$ is a
$p\times p$ weight matrix.
Following the augmentation principle of
\citet{shan2026sada}, we define the prediction-assisted
estimator $\widehat\beta(W)$ as the solution to
\begin{equation}
U_n^{\mathrm{aug}}(\beta;W)
=
U_\cL(\beta)
+
W^\T
\big\{
U_\cU^{\mathrm{pred}}(\beta)
-
U_\cL^{\mathrm{pred}}(\beta)
\big\}
=0.
\label{eq:augmented-score}
\end{equation}

Under the assumed exchangeability of the labelled and
unlabelled samples, the auxiliary scores
$U_\cU^{\mathrm{pred}}(\beta)$ and
$U_\cL^{\mathrm{pred}}(\beta)$ have the same population
counterpart, irrespective of prediction accuracy.
As established in the proof of Theorem~\ref{thm:working},
their difference converges in probability to zero under
appropriate regularity conditions. The augmented score
therefore has the same population limit as the labelled-only
IPCW score for any fixed weight matrix $W$, preserving
the target estimand $\beta_\tau^*$.
The choice of $W$ is thus a matter of efficiency rather
than estimand selection, and our objective is to choose
$W$ to exploit informative predictions while protecting
against asymptotic efficiency loss.

\subsection{Asymptotic properties and efficiency guarantees}
\label{subsec:theory-working}

\noindent
We establish the asymptotic properties of $\widehat\beta(W)$
for a fixed weight matrix $W$, identify the optimal weight
matrix, and develop a data-adaptive procedure for estimating
it. Our theoretical development and subsequent variance
estimation rely on the asymptotically linear representations
of the labelled-only IPCW score and the prediction-based
auxiliary scores given in Lemma~\ref{lem:iid} below.

Write $e^T(t)=e^T(\beta_\tau^*,t)$, let $F_T$
be the distribution function of $T$, and define the working
baseline cumulative hazard $\Lambda^*$ by
$d\Lambda^*(t)=dF_T(t)/s^{T,(0)}(\beta_\tau^*,t)$.
For $i\in\cL$, let $O_i$ denote the observed data, let
$M_i^*(t)={N_i(t)-\int_0^tY_i(u)\exp(X_i^\T\beta_\tau^*)\,d\Lambda^*(u)}$
be the working residual process, and let $M^{*,T}$ be
its counterpart in the absence of censoring, with
$(N^T,Y^T,X)$ in place of $(N_i,Y_i,X_i)$.
Let $\chi_i(t,x)$ denote the influence function of
$\widehat G$, so that
$\widehat G(t\mid x)-G(t\mid x)=n^{-1}\sum_{i\in\cL}\chi_i(t,x)
+o_p(n^{-1/2})$ uniformly in $t\leq\tau$ and $x$
(Supplementary Material, Condition~\ref{cond:censoring}).
For the $k$th prediction rule, let $F_k$ be the distribution
function of $\widehat T_k=h_k(X,Z)$, and let
$s_k^{(0)}(\beta,t)$, $e_k(\beta,t)$ and
$\Psi_k^{\mathrm{pred}}(\beta)$ denote the population
counterparts of $S_{k,\cA}^{\mathrm{pred},(0)}(\beta,t)$,
$\overline X_{k,\cA}^{\mathrm{pred}}(\beta,t)$ and
$U_{k,\cA}^{\mathrm{pred}}(\beta)$, respectively.

\begin{lemma}
\label{lem:iid}
Suppose that $C\indep T\mid X$ and that
Conditions~\ref{cond:common}--\ref{cond:censoring}
in the Supplementary Material hold.

\begin{enumerate}

\item[(i)] The labelled-only IPCW score satisfies
\[
U_\cL(\beta_\tau^*)
=
\frac{1}{n}\sum_{i\in\cL}\phit_i
+o_p(n^{-1/2}),
\qquad
\phit_i=\phi_i+\phi_i^G,
\]
where
$\phi_i=\int_0^\tau\{X_i-e^T(t)\}G(t\mid X_i)^{-1}\,dM_i^*(t)$,
\[
\phi_i^G
=
-E\left[
\int_0^\tau
\frac{\{X-e^T(t)\}\chi_i(t,X)}{G(t\mid X)}\,dM^{*,T}(t)
\,\Big|\,O_i
\right].
\]

\item[(ii)] For each $k$ and $\cA=\cL$ or $\cU$,
\[
U_{k,\cA}^{\mathrm{pred}}(\beta_\tau^*)
-
\Psi_k^{\mathrm{pred}}(\beta_\tau^*)
=
\frac{1}{|\cA|}\sum_{i\in\cA}\phi_{ki}
+o_p(|\cA|^{-1/2}),
\]
where
\[
\begin{split}
\phi_{ki}
={}&
I(\widehat T_{ki}\leq\tau)
\{X_i-e_k(\beta_\tau^*,\widehat T_{ki})\}
-\Psi_k^{\mathrm{pred}}(\beta_\tau^*)\\
&-\int_{[0,\,\widehat T_{ki}\wedge\tau]}
\frac{\exp(X_i^\T\beta_\tau^*)}{s_k^{(0)}(\beta_\tau^*,t)}
\{X_i-e_k(\beta_\tau^*,t)\}\,dF_k(t).
\end{split}
\]

\end{enumerate}
\end{lemma}

In part~(i) of Lemma~\ref{lem:iid}, $\phi_i$ represents
the influence contribution of the IPCW score with known
censoring weights, whereas $\phi_i^G$ accounts for the
first-order effect of estimating the censoring survival
function. In part~(ii), the representation holds for any
fixed $\beta$, with the generally nonzero centring term
$\Psi_k^{\mathrm{pred}}(\beta)$ cancelling in the
labelled--unlabelled contrast in \eqref{eq:augmented-score}.
Let $\Phi_i=(\phi_{1i}^\T,\ldots,\phi_{Ki}^\T)^\T$.
These asymptotically linear representations provide the
basis for the following theorem.

\begin{theorem}
\label{thm:working}
Suppose that $C\indep T\mid X$, that $n/N\to\rho\in(0,1)$,
and that Conditions~\ref{cond:common}--\ref{cond:censoring}
in the Supplementary Material hold.

\begin{enumerate}

\item[(i)] For any fixed $W$, with probability tending to one,
the augmented estimating equation \eqref{eq:augmented-score}
has a unique solution $\widehat\beta(W)$ in a neighbourhood
of $\beta_\tau^*$, and
\[
\sqrt{n}\{\widehat\beta(W)-\beta_\tau^*\}
\to N\{0,H^{-1}V(W)H^{-\T}\}
\quad\text{in distribution},
\]
where
\[
V(W)
=
\Sigma_T-\Gamma^\T W-W^\T\Gamma
+\frac{1}{1-\rho}W^\T\Sigma_AW,
\]
with $\Sigma_T=\operatorname{var}(\phit_i)$,
$\Sigma_A=\operatorname{var}(\Phi_i)$,
$\Gamma=\operatorname{cov}(\Phi_i,\phit_i)$
and $H$ the derivative of $\Psi_\tau$ at $\beta_\tau^*$.

\item[(ii)] The optimal weight matrix is
$W^{\mathrm{opt}}=(1-\rho)\Sigma_A^{-1}\Gamma$,
in the sense that $V(W^{\mathrm{opt}})\preceq V(W)$
for any $W$, where $\preceq$ denotes the positive
semidefinite ordering. In particular,
\[
V(W^{\mathrm{opt}})
=
\Sigma_T-(1-\rho)\Gamma^\T\Sigma_A^{-1}\Gamma
\preceq \Sigma_T,
\]
with equality if and only if $\Gamma=0$.
Thus, the asymptotic covariance of
$\widehat\beta(W^{\mathrm{opt}})$ is no greater than
that of the labelled-only IPCW estimator
$\widehat\beta_\cL$, whose asymptotic covariance is
$H^{-1}\Sigma_TH^{-\T}$.

\item[(iii)] If $\widehat W\to W^{\mathrm{opt}}$ in probability,
then the prediction-assisted estimator
$\widehat\beta=\widehat\beta(\widehat W)$ satisfies
\[
\sqrt{n}(\widehat\beta-\beta_\tau^*)
\to N\{0,H^{-1}V(W^{\mathrm{opt}})H^{-\T}\}
\quad\text{in distribution}.
\]
Thus, $\widehat\beta$ attains the optimal asymptotic
covariance and achieves asymptotic efficiency dominance
over the labelled-only IPCW estimator $\widehat\beta_\cL$.

\end{enumerate}
\end{theorem}

The asymptotic covariance in Theorem~\ref{thm:working}
accounts for the first-order effect of estimating the
censoring survival function through the contribution
$\phi_i^G$. As shown in the Supplementary Material,
this contribution vanishes when the working Cox model
\eqref{eq:cox-model} is correctly specified over $[0,\tau]$,
but generally needs to be accounted for under model
misspecification.

Parts (ii) and (iii) of Theorem~\ref{thm:working} establish
the optimality and safety of the proposed estimation
procedure. In particular, with a consistent estimator
of $W^{\mathrm{opt}}$, every linear combination of the
regression coefficients is estimated asymptotically at
least as efficiently as by the labelled-only IPCW
estimator, regardless of prediction quality and whether
the working Cox model is correctly specified.
The magnitude of the efficiency gain depends on the
joint covariance structure of the target and auxiliary
influence contributions, rather than on the accuracy
of the predicted event times alone.

Another appealing feature of the proposed procedure is
that incorporating additional prediction rules cannot
reduce asymptotic efficiency, as formalised in the
following corollary.

\begin{corollary}[Monotonicity when adding prediction rules]
\label{cor:adaptivity}
If one collection of prediction rules is a subset of another and the weights are optimised for each collection, the optimal asymptotic covariance of the larger collection is no larger, in the positive semidefinite order, than that of the smaller one.
\end{corollary}
The proof is given in the Supplementary Material.
This result provides an asymptotic justification for jointly
incorporating multiple, potentially dependent predictions of
unknown quality without prior selection. The optimal weighting
accounts for their informativeness and dependence, although
the additional variability arising from estimating the weights
may offset efficiency gains in finite samples.

\medskip
\noindent\textit{Optimal weighting and variance estimation.}
To implement the proposed procedure, we estimate the
optimal weight matrix $W^{\mathrm{opt}}$ using empirical
counterparts of the influence contributions introduced above.
Let $\widehat{\phit}_i$ and $\widehat\Phi_i$ denote the
plug-in estimates of $\phit_i$ and $\Phi_i$, respectively,
obtained by replacing the unknown population quantities
with their empirical counterparts and evaluating them at
the labelled-only IPCW estimator $\widehat\beta_\cL$.
The target contributions $\widehat{\phit}_i$ are computed
using the labelled sample and the estimated censoring
survival function $\widehat G$, whereas the auxiliary
contributions $\widehat\Phi_i$ are computed using the
combined labelled and unlabelled samples.

Let $\widehat\Sigma_A$ be the empirical covariance matrix
of $\widehat\Phi_i$ over $\cL\cup\cU$, and let
$\widehat\Gamma$ be the empirical cross-covariance matrix
of $\widehat\Phi_i$ and $\widehat{\phit}_i$ over $\cL$.
Replacing the population quantities in $W^{\mathrm{opt}}$
by their empirical counterparts yields
\begin{equation}
\widehat W
=
\frac{m}{N}\widehat\Sigma_A^{-1}\widehat\Gamma.
\label{eq:estimated-weight}
\end{equation}
The final prediction-assisted estimator is then given by
$\widehat\beta=\widehat\beta(\widehat W)$.

For variance estimation, we recompute the plug-in
influence contributions at $\widehat\beta$, keeping
$\widehat W$ fixed.
Let $\widehat V_\cL$ and $\widehat V_\cU$ denote the
empirical covariance matrices of
$\widehat{\phit}_i-\widehat W^\T\widehat\Phi_i$
over $\cL$ and $\widehat W^\T\widehat\Phi_i$
over $\cU$, respectively.
We estimate the covariance matrix of $\widehat\beta$ by
\begin{equation}
\widehat V_\beta
=
\frac{1}{n}\widehat H^{-1}
\left(
\widehat V_\cL+\frac{n}{m}\widehat V_\cU
\right)
\widehat H^{-\T},
\label{eq:variance-estimator}
\end{equation}
where $\widehat H=\widehat H(\widehat\beta)$, with
\begin{equation}
\widehat H(\beta)
=
\frac{\partial U_\cL(\beta)}{\partial\beta^\T}
=
-\frac{1}{n}\sum_{i\in\cL}
\int_0^\tau
\widehat w_i(t)V_\cL^w(\beta,t)\,dN_i(t),
\label{eq:estimated-hessian}
\end{equation}
and
$V_\cL^w(\beta,t)=S_\cL^{w,(2)}(\beta,t)/S_\cL^{w,(0)}(\beta,t)
-\overline X_\cL^w(\beta,t)^{\otimes 2}$.

The following proposition establishes the consistency
of the estimated optimal weight matrix and the
variance estimator.

\begin{proposition}
\label{prop:consistency-working}
Under the conditions of Theorem~\ref{thm:working},
with $\widehat G$ obtained from a Cox model for the
censoring time given $X$,
the estimated weight matrix in \eqref{eq:estimated-weight}
and the variance estimator in \eqref{eq:variance-estimator}
satisfy
\[
\widehat W\xrightarrow{p}W^{\mathrm{opt}},
\qquad
n\widehat V_\beta
\xrightarrow{p}
H^{-1}V(W^{\mathrm{opt}})H^{-\T}.
\]
\end{proposition}

The proof is given in the Supplementary Material.
Together with Theorem~\ref{thm:working},
Proposition~\ref{prop:consistency-working} establishes
that the proposed estimator $\widehat\beta$ attains
the optimal asymptotic covariance and that
$\widehat V_\beta$ can be used to construct
asymptotically valid Wald confidence intervals and
hypothesis tests, whether or not the working Cox
model is correctly specified.

\subsection{Sources of efficiency gains}
\label{subsec:gain}

\noindent
As follows from parts (ii) and (iii) of
Theorem~\ref{thm:working}, the proposed estimator can
improve statistical efficiency while guaranteeing no
loss of asymptotic efficiency relative to the
labelled-only IPCW estimator, with the reduction in
asymptotic covariance given by
$(1-\rho)H^{-1}\Gamma^\T\Sigma_A^{-1}\Gamma H^{-\T}$.
We now examine the sources of these potential efficiency
gains and the factors that determine their magnitude.

As in conventional regression settings
\citep{shan2026sada}, the efficiency gain depends on
how well the auxiliary influence contributions capture
the component of the target influence contribution
that is predictable from the information used to
construct the predictions. Specifically, since $\Phi$
is a function of $(X,Z)$ and both $\Phi$ and $\phit$
have mean zero,
$\Gamma=E(\Phi\phit^\T)=E\{\Phi E(\phit\mid X,Z)^\T\}$.
Thus, the potential for efficiency gains depends on
the extent to which the target influence contribution
$\phit$ can be predicted from $(X,Z)$, whereas the
actual gains depend on how effectively the prediction-based
auxiliary influence contributions capture this predictable
component. The following proposition characterises
$E(\phit\mid X,Z)$ and $E(\phit\mid X)$ in terms of
the underlying conditional hazards and establishes
upper bounds on the achievable efficiency gains.

\begin{proposition}
\label{prop:gain}
Suppose that the conditions of Theorem~\ref{thm:working}
hold.

\begin{enumerate}

\item[(i)] Let $S(t\mid X)=\pr(T\geq t\mid X)$ and
$\Lambda(t\mid X)$ denote the conditional survival
and cumulative hazard functions of $T$ given $X$,
respectively. Then
\begin{equation}
E(\phit\mid X)
=
\int_0^\tau
\{X-e^T(t)\}S(t\mid X)
\left\{
d\Lambda(t\mid X)
-
\exp(X^\T\beta_\tau^*)\,d\Lambda^*(t)
\right\}.
\label{eq:conditional-target-X}
\end{equation}
In particular, $E(\phit\mid X)=0$ when the working
Cox model \eqref{eq:cox-model} is correctly specified
over $[0,\tau]$.

\item[(ii)] If, in addition, $C\indep(T,Z)\mid X$, then
$E(\phit\mid T,X,Z)=\phi^T$,
where $\phi^T=\int_0^\tau\{X-e^T(t)\}\,dM^{*,T}(t)$
is the target influence contribution
in the absence of censoring.
Consequently, letting $S(t\mid X,Z)$ and
$\Lambda(t\mid X,Z)$ denote the conditional survival
and cumulative hazard functions of $T$ given $(X,Z)$,
respectively, we have
\begin{equation}
E(\phit\mid X,Z)
=
\int_0^\tau
\{X-e^T(t)\}S(t\mid X,Z)
\left\{
d\Lambda(t\mid X,Z)
-
\exp(X^\T\beta_\tau^*)\,d\Lambda^*(t)
\right\},
\label{eq:conditional-target-XZ}
\end{equation}
and $\Gamma=\operatorname{cov}(\Phi,\phi^T)$.

\item[(iii)] Let
\( 
\nu_X=E(\phit\mid X)\) and \(
\nu_Z=E(\phit\mid X,Z)-E(\phit\mid X).
\)
Then $\nu_Z$ is uncorrelated with every square-integrable
function of $X$, and
\begin{equation}
\Gamma^\T\Sigma_A^{-1}\Gamma
\preceq
\operatorname{var}(\nu_X)
+
\operatorname{var}(\nu_Z).
\label{eq:efficiency-gain-bound}
\end{equation}
If all prediction rules depend on $X$ alone, the
upper bound reduces to $\operatorname{var}(\nu_X)$.
Under the additional censoring assumption in part (ii),
$\nu_Z=0$ if $T\indep Z\mid X$.

\end{enumerate}
\end{proposition}

Proposition~\ref{prop:gain} identifies two sources of
potential efficiency gains. The first arises from
misspecification of the working Cox model. When the model
is correctly specified over $[0,\tau]$, part (i) implies
that $E(\phit\mid X)=0$. Consequently, predictions based
solely on the target covariates $X$ cannot improve
first-order efficiency. Under model misspecification,
however, the Cox projection generally depends on the
distribution of $X$, about which the unlabelled sample
provides additional information. Predictions based on
$X$ alone can therefore improve efficiency. This
phenomenon parallels that established in semi-supervised
regression with uncensored outcomes
\citep{chakrabortty2018efficient,shan2026sada}.

The second source arises from additional prognostic
information in $Z$ beyond that contained in $X$.
Under the additional censoring assumption in part (ii),
even when the working Cox model is correctly specified,
$E(\phit\mid X,Z)$ need not vanish, as the conditional
hazard of $T$ given $(X,Z)$ may differ from that given
$X$ alone. Thus, predictions incorporating additional
prognostic information can improve efficiency regardless
of whether the working Cox model is correctly specified.

Part (iii) quantifies the potential efficiency gains
from these two sources through the uncorrelated
components $\nu_X$ and $\nu_Z$. Predictions based on
$X$ alone can exploit only the first component, whereas
predictions incorporating $Z$ can exploit both.
The actual efficiency gains depend on how well the
auxiliary influence contributions capture these
predictable components. These findings suggest that,
when constructing auxiliary predictions, it is desirable
to exploit prognostic information beyond the target
covariates, without having to incorporate such
information into the working Cox model.

The stronger censoring assumption in part (ii) facilitates
the interpretation of the second source of efficiency
gains in terms of additional prognostic information
about the event time. Without this assumption, $\nu_Z$
may also reflect the association between the auxiliary
information and the censoring mechanism
(Supplementary Material, Remark~\ref{rem:gain-z-censoring}).
Importantly, the asymptotic normality and efficiency
guarantees in Theorem~\ref{thm:working} do not require
this additional assumption.

\section{Simulation}
\label{sec:simulation}

\subsection{Simulation design}
\label{subsec:sim-design}

We conduct simulation studies to evaluate the estimation
accuracy, inferential validity and efficiency gains of
the proposed method under correct specification and
different forms of misspecification of the working Cox
model, with auxiliary predictions of varying quality.
Throughout, let $X=(X_1,X_2)^\T$ denote the target
covariates and set $\beta=(1,0.5)^\T$.
The covariates $X_1\sim\mathrm{Bernoulli}(0.5)$ and
$X_2\sim N(0,1)$ are generated independently, except
where otherwise specified. We consider four settings.

\noindent\textit{Setting 1 (Correctly specified Cox model).}
Event times are generated from the proportional hazards
model
\( 
\lambda(t\mid X)=0.1\exp(X^\T\beta).
\)
Two auxiliary variables are generated as
\( 
Z_j=\log T+\mu_j+\sigma_j\varepsilon_j
\)
($j=1,2$), where $(\mu_1,\mu_2)=(0,1)$,
$(\sigma_1,\sigma_2)=(0.5,100)$,
and $\varepsilon_1$ and $\varepsilon_2$ are independent
standard normal errors. This construction makes $Z_1$
highly informative about $T$, whereas $Z_2$ carries
little information about $T$. With the working Cox model correctly specified, this
setting isolates the potential efficiency gains from
additional prognostic information beyond $X$ and
examines the safety of incorporating poorly informative
auxiliary predictions.

\noindent\textit{Setting 2 (Non-proportional hazards).}
The data are generated as in Setting 1, except that
the effect of $X_1$ on the log hazard is time-varying,
with a coefficient of $1$ for $t\leq 2$ and $-1$
for $t>2$, and $(\sigma_1,\sigma_2)=(0.5,1)$.
This setting represents misspecification arising from
time-varying covariate effects, with two auxiliary
surrogates of differing informativeness.

\noindent\textit{Setting 3 (Omitted prognostic covariates).}
Event times are generated from
$\lambda(t\mid X,Z)=0.1\exp(X^\T\beta+2Z_1+Z_2)$,
where $Z_1$ and $Z_2$ are independent standard normal
variables, independent of $X$. Although the proportional
hazards model is correctly specified conditional on
$(X,Z)$, the working Cox model involving $X$ alone is
misspecified. This setting evaluates the benefit of
incorporating additional prognostic covariates through
auxiliary predictions without including them in the
target regression model.

\noindent\textit{Setting 4 (Nonlinear covariate effects).}
The covariate $X_2$ is generated from a uniform distribution
on $(-\sqrt{3},\sqrt{3})$, and event times are generated
from
$\lambda(t\mid X)={0.1\exp\{X^\T\beta+2(X_2^2-1)+2(X_1-0.5)X_2\}}$.
No additional auxiliary variables are available.
This setting evaluates whether predictions based solely
on the target covariates can improve estimation efficiency
when the functional form of the working Cox model is
misspecified.

Censoring times are generated independently of $(T,X,Z)$
from exponential distributions, with rates chosen to yield
censoring proportions of approximately 25\% and 50\%.
In each replicate, all estimators use censoring weights
from a Cox model for the censoring time given $X$,
fitted to the labelled sample.
The time horizons $\tau$ are prespecified and held fixed
across replicates, with values $3.96$, $6.37$,
$3.55$ and $5.36$ in Settings 1--4, respectively,
corresponding approximately to the population median
event times under the respective data-generating mechanisms.
For each setting, the target regression parameter
$\beta_\tau^*$ is approximated by fitting the working
Cox model over $[0,\tau]$ to a large independent
uncensored sample of $10^6$ subjects.

\noindent\textit{Construction of auxiliary predictions.}
For each setting, we construct two prediction rules by
fitting Cox regression models to an independent uncensored
training sample of 20,000 subjects. In Settings 1--3,
the two models use $(X,Z_1)$ and $(X,Z_2)$ as predictors,
respectively. In Setting 4, the two models use
$(X,X_2^2)$ and $(X,X_1X_2)$, respectively, so that both
prediction rules depend solely on the target covariates.
Each rule predicts the median of the fitted conditional
survival distribution and is held fixed across simulation
replicates.

The Spearman correlations between the predicted and
true event times in Settings 1--4 are $0.94$, $0.96$,
$0.78$ and $0.74$, respectively, for the first prediction
rule, and $0.51$, $0.87$, $0.46$ and $0.30$, respectively,
for the second.

\noindent\textit{Performance evaluation.}
We consider labelled sample sizes $n\in\{200,500\}$
and unlabelled sample sizes $m\in\{1000,3000\}$,
with 2,000 independent simulation replicates for each
configuration. We compare the labelled-only IPCW estimator
with \method{} using each prediction rule separately
and both rules jointly, referring to the latter as the
joint estimator. All estimators target the same regression
parameter $\beta_\tau^*$.

We assess estimation accuracy and inferential validity
using empirical bias and coverage probabilities of
nominal 95\% Wald confidence intervals, respectively.
Relative efficiency is measured by the ratio of the
mean squared error of the labelled-only IPCW estimator
to that of the prediction-assisted estimator, with
values greater than one indicating improved performance.
For conciseness, we present results for the coefficient
of $X_1$ under 25\% censoring in the main paper, with
the remaining results reported in the Supplementary
Material.

\subsection{Results}
\label{subsec:sim-results}

The Supplementary Material illustrates numerically the
dependence of the conventional Cox partial-likelihood
estimand on the censoring distribution and duration of
follow-up under model misspecification, as discussed in
Section~\ref{subsec:estimand-working}.
All results below are evaluated relative to the
prespecified estimand $\beta_\tau^*$.

\begin{figure}[!htbp]
\centering
\includegraphics[width=\textwidth]{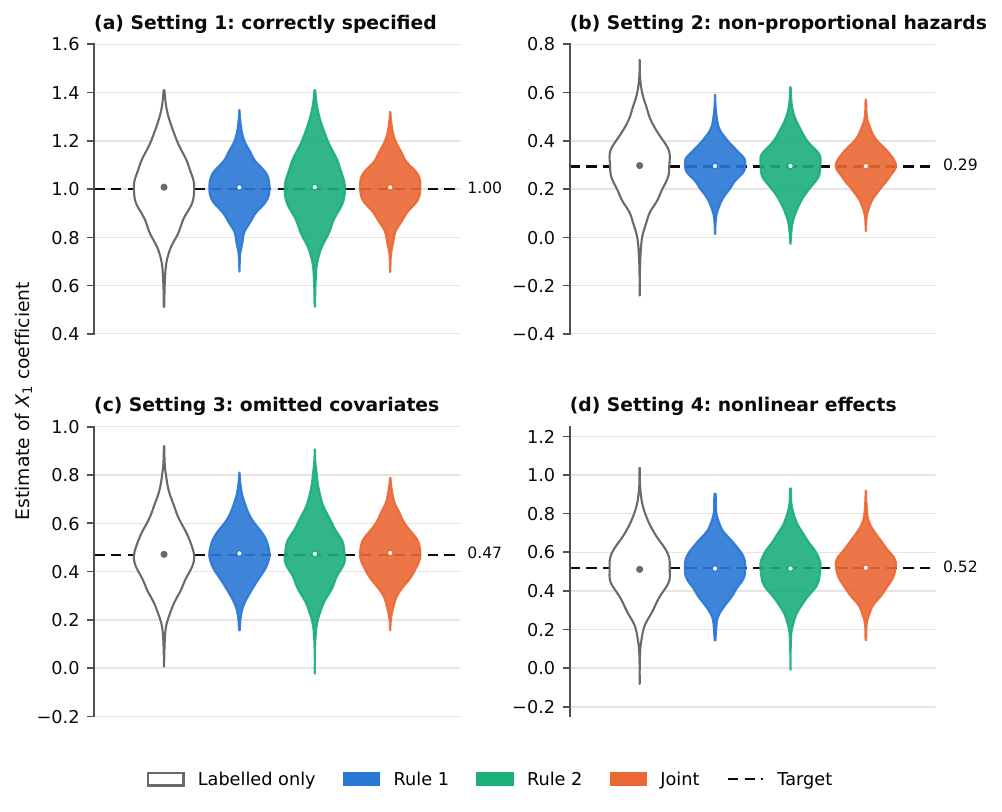}
\caption{Distributions of the estimated coefficient of
$X_1$ across 2,000 simulation replicates in Settings 1--4,
with $n=500$, $m=3000$ and 25\% censoring, for the
labelled-only IPCW estimator (hollow) and \method{} with
prediction rule 1, prediction rule 2 or both rules jointly.
Rules 1 and 2 are Cox models fitted on $(X,Z_1)$ and
$(X,Z_2)$ in Settings 1--3 and on $(X,X_2^2)$ and
$(X,X_1X_2)$ in Setting 4.
Dots indicate empirical means and dashed horizontal
lines indicate the target values.}
\label{fig:simulation-distributions}
\end{figure}

Figure~\ref{fig:simulation-distributions} shows the
distributions of the estimated coefficient of $X_1$
with $n=500$, $m=3000$ and 25\% censoring.
Both the labelled-only IPCW estimator and the
prediction-assisted estimators are centred near the
target values across all four settings, irrespective
of whether the working Cox model is correctly specified.
The prediction-assisted estimators generally exhibit
less variability than the labelled-only estimator,
with the extent of variance reduction varying across
prediction rules and simulation settings.
In Setting 1, prediction rule 1 substantially reduces
the variability of the estimates, whereas prediction
rule 2, which exploits a poorly informative auxiliary
variable, yields a distribution similar to that of
the labelled-only estimator.
Incorporating both predictions yields a distribution
comparable to that obtained using rule 1 alone.
In Settings 2--4, the joint estimator exhibits less
variability than either of the estimators based on
individual prediction rules.
Notably, the reduction in variability in Setting 4
is achieved using predictions based solely on the
target covariates.
These results illustrate the ability of the proposed
method to adapt to auxiliary predictions of varying
informativeness without introducing appreciable bias.

\begin{figure}[!htbp]
\centering
\includegraphics[width=\textwidth]{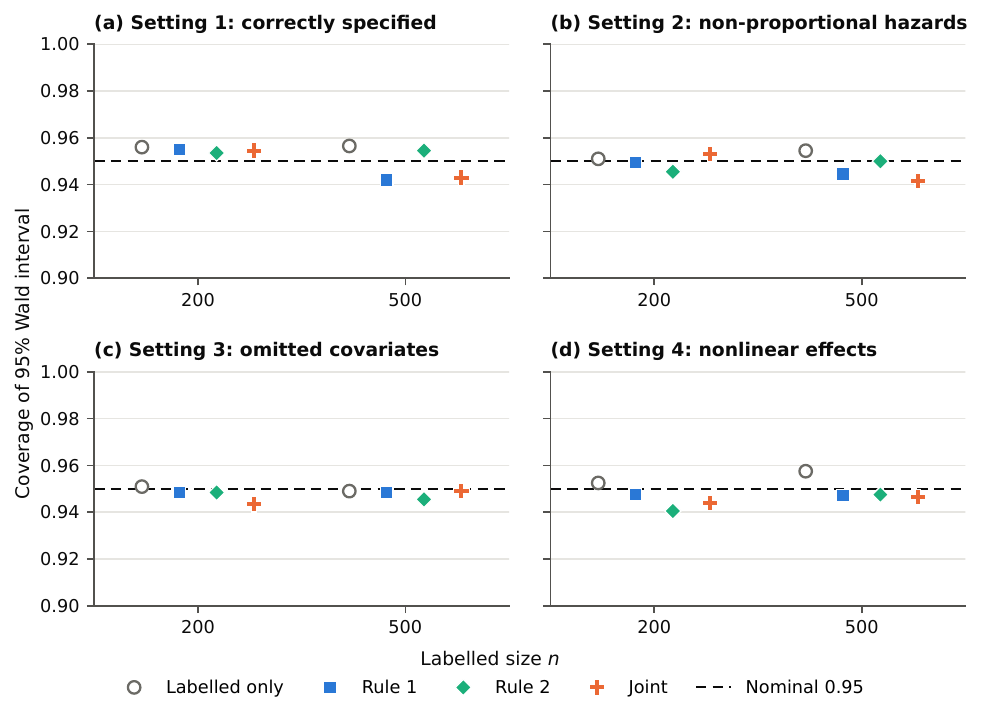}
\caption{Empirical coverage probabilities of nominal
95\% Wald confidence intervals for the $X_1$ component
of $\beta_\tau^*$ in Settings 1--4, with $n=200$ and
$500$, $m=3000$ and 25\% censoring, for the labelled-only
IPCW estimator (hollow circles) and \method{} with
prediction rule 1, prediction rule 2 or both rules jointly.
Rules 1 and 2 are Cox models fitted on $(X,Z_1)$ and
$(X,Z_2)$ in Settings 1--3 and on $(X,X_2^2)$ and
$(X,X_1X_2)$ in Setting 4. The dashed horizontal
line indicates the nominal coverage probability.}
\label{fig:sim-coverage}
\end{figure}

Figure~\ref{fig:sim-coverage} shows that the empirical
coverage probabilities of the nominal 95\% Wald
confidence intervals are close to the nominal level
for all estimators across the four settings.
Across all settings and sample sizes with 25\% censoring,
the empirical coverage probabilities for \method{} are
consistently close to the nominal level of 0.95, ranging
from 0.94 to 0.96, regardless of whether the working
Cox model is correctly specified.

\begin{figure}[!htbp]
\centering
\includegraphics[width=\textwidth]{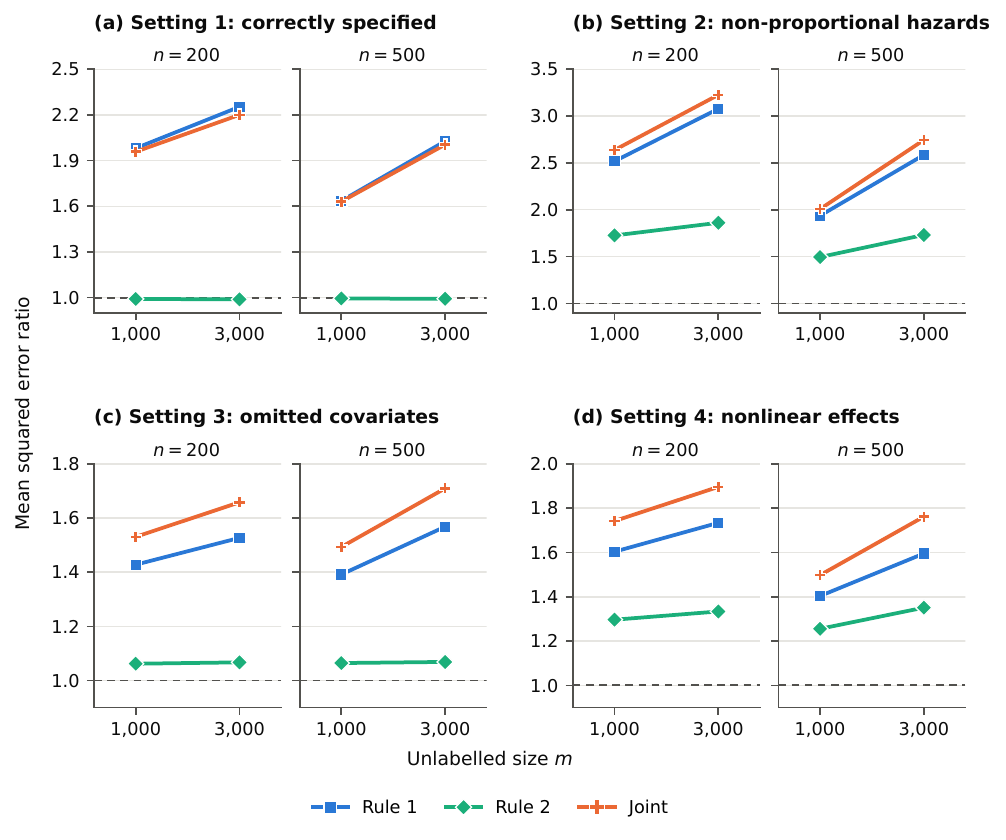}
\caption{Ratios of the mean squared error of the
labelled-only IPCW estimator to that of \method{}
with prediction rule 1, prediction rule 2 or both rules
jointly, for the coefficient of $X_1$ in Settings 1--4
with $n=200$ and $500$ and 25\% censoring, plotted
against the unlabelled sample size $m$.
Rules 1 and 2 are Cox models fitted on $(X,Z_1)$ and
$(X,Z_2)$ in Settings 1--3 and on $(X,X_2^2)$ and
$(X,X_1X_2)$ in Setting 4. The dashed horizontal lines
indicate a ratio of one.}
\label{fig:simulation-mse}
\end{figure}

Figure~\ref{fig:simulation-mse} shows that \method{}
with prediction rule 1 reduces the mean squared error
in all four settings. The efficiency gains increase
with the unlabelled sample size and, for a given
unlabelled sample size, are generally greater when
the labelled sample is smaller, consistent with the
factor $1-\rho$ in Theorem~\ref{thm:working}.
With $n=500$, $m=3000$ and 25\% censoring, the mean
squared error ratios for the joint estimator are
2.00, 2.74, 1.71 and 1.76 in Settings 1--4,
respectively. The corresponding ratios under 50\%
censoring are 1.64, 2.10, 1.55 and 1.57
(see the Supplementary Material).

The simulation results illustrate the two sources of
efficiency gains characterised in
Proposition~\ref{prop:gain}.
In Setting 1, where the working Cox model is correctly
specified, prediction rule 1, which exploits informative
auxiliary information beyond $X$, yields substantial
efficiency gains. In contrast, prediction rule 2
provides essentially no efficiency improvement, with
mean squared error ratios ranging from 0.98 to 0.99.
Incorporating both predictions reduces the mean squared
error ratio relative to using rule 1 alone by at most
4\% when $n=200$ and 1\% when $n=500$, reflecting the
finite-sample cost of estimating additional weights.

For the coefficient of $X_1$ in Settings 2--4, jointly
incorporating both predictions yields greater efficiency
gains than using either
prediction separately, illustrating the benefit of
adaptive aggregation of multiple predictions.
Setting 4 is particularly noteworthy because both
prediction rules depend solely on the target covariates
$X$. With $n=500$, $m=3000$ and 25\% censoring, the
mean squared error ratios for the joint estimator are
1.76 and 2.15 for the two regression coefficients,
respectively. These results illustrate that substantial
efficiency gains are possible under model misspecification,
even in the absence of additional prognostic information.

\section{Data analysis}
\label{sec:real_data}

\subsection{Study population and evaluation design}
\label{subsec:data-design}

We illustrate the potential of leveraging LLM-generated
survival predictions to improve statistical efficiency
in Cox regression using mortality data from the
National Health and Nutrition Examination Survey
(NHANES). NHANES is a nationally representative survey
of the civilian noninstitutionalised population of
the United States, conducted in two-year cycles,
with mortality outcomes ascertained through linkage
to the National Death Index \citep{nchs2022lmf}.

NHANES provides a natural setting for semi-supervised
survival regression, as mortality outcomes for
participants in more recent survey cycles may not yet
be available, despite the availability of rich
demographic, clinical and laboratory information.
For example, the 2019--2023 survey cycles include
8,233 adults aged 40--79 years with complete covariate
information whose mortality outcomes have not yet
been ascertained through record linkage.
Such participants could constitute an unlabelled
sample in a practical application of our method.

To evaluate estimation accuracy and efficiency gains,
we conduct a proof-of-concept analysis using participants
from earlier survey cycles with available mortality
outcomes. By artificially masking the outcome
information for a randomly selected subset of
participants, we create a semi-supervised setting
while retaining the estimate based on all available
outcomes as a reference for evaluating the performance
of the proposed method.

The analysis pool comprises 27,396 adults aged
40--79 years from the 1999--2018 survey cycles with
complete information on the variables required for
our analysis, among whom 2,969 deaths occurred within
10 years of enrolment.
We randomly partition the analysis pool 500 times,
with 20\% of the participants assigned to the labelled
sample and the remaining 80\% to the unlabelled sample.
Each partition thus consists of 5,479 labelled and
21,917 unlabelled subjects, with the mortality outcome
information masked for the latter.
The reference estimate is obtained by applying the
labelled-only IPCW estimation procedure to the entire
analysis pool using all available mortality outcomes.

\noindent\textit{Large language models.}
We employ two large language models (LLMs), GPT-6 Luna
and gpt-4.1-nano, as black-box prediction tools,
chosen to represent a more capable and a less capable
model.
For each participant, the LLMs are provided with
demographic, clinical and laboratory information
and prompted to predict the probabilities of death
within several years of the examination.
The predicted probabilities are converted into
predicted event times through the implied survival
curves, which are used to construct the
auxiliary scores in \eqref{eq:auxiliary-score}.
The predictions are generated once and held fixed
across all random partitions.
We consider the proposed estimator using predictions
from each LLM separately and both LLMs jointly.
Details of the prompts, prediction protocols and
conversion of predicted probabilities into predicted
event times are provided in the Supplementary Material.

\noindent\textit{Auxiliary predictions of varying
informativeness.}
To further investigate how the efficiency gains depend
on the informativeness of the auxiliary predictions,
we consider additional scenarios in which the LLM is
provided with artificially generated auxiliary
information of varying quality.
The availability of observed survival outcomes for all
participants in the analysis pool allows us to construct
such information in a controlled manner.
Specifically, for each participant, including those whose
outcomes are subsequently masked, we generate
$T^\dagger=\Tt+\sigma|\varepsilon|$ with $\sigma\in\{1,5,10\}$,
where $\varepsilon$ is a standard normal variable drawn
independently for each participant, the same draw is
used for every value of $\sigma$, and $\sigma$ is
expressed in years.
For each value of $\sigma$, GPT-6 Luna is provided with
$(T^\dagger,\Delta)$ in addition to the participant
characteristics to generate a corresponding set of
predicted event times.
Varying $\sigma$ controls the degree of perturbation
of the observed follow-up time.
For each value of $\sigma$, we consider the proposed
estimator using these predictions alone and jointly
with the predictions from both LLMs based on participant
characteristics alone.
These scenarios are designed to illustrate the potential
efficiency gains achievable when more informative
auxiliary data are available to the LLM, rather than
to represent information actually available in NHANES.

\noindent\textit{Performance evaluation.}
All estimators target the regression parameter
$\beta_\tau^*$ defined in
Section~\ref{subsec:estimand-working}.
Since the true parameter is unknown, we evaluate
estimation performance relative to the full-pool
reference estimate. For each regression coefficient,
we calculate
$\mathrm{MSE}=500^{-1}\sum_{r=1}^{500}
(\widehat\beta_r-\widehat\beta_{\mathrm{pool}})^2$,
where $\widehat\beta_r$ is the estimate from the $r$th
random partition and $\widehat\beta_{\mathrm{pool}}$
is the corresponding full-pool reference estimate.
We measure relative performance by the ratio
$\mathrm{MSE}_L/\mathrm{MSE}$, where $\mathrm{MSE}_L$
is calculated analogously for the labelled-only IPCW
estimator. Ratios greater than one indicate improved
estimation accuracy over this estimator.

\subsection{Cardiovascular risk factors and mortality}
\label{subsec:nhanes}

We investigate the associations of five established
cardiovascular risk factors, namely systolic blood pressure,
total cholesterol, high-density lipoprotein cholesterol,
glycated haemoglobin and body mass index, with all-cause
mortality over a 10-year time horizon ($\tau=10$),
adjusting for age and sex.
These routinely measured risk factors are commonly used
in cardiovascular risk assessment and health evaluation
\citep{goff2014guideline,lloydjones2022essential},
and cardiovascular health metrics incorporating several
of these factors have previously been associated with
all-cause mortality in NHANES data
\citep{yang2012trends}.
The age range of the study population and the 10-year
time horizon are motivated by the pooled cohort equations
for cardiovascular risk assessment
\citep{goff2014guideline}.
The five risk factors are winsorised at their 0.5th
and 99.5th percentiles and standardised.

The target covariates $X$ thus comprise the five
cardiovascular risk factors, age and sex.
The auxiliary information $Z$ includes education,
income, self-rated health, medication use, medical
history, smoking, alcohol use, laboratory measurements
and other demographic characteristics.
Some of these variables, such as medication use and
medical history, may reflect the cardiovascular risk
factors themselves, and adjusting for them in the
target regression model would change the scientific
question.
Our approach allows their prognostic information to
be exploited through auxiliary predictions without
altering the target regression estimand.
Both $X$ and $Z$ are supplied to the LLMs to generate
the survival predictions.

\noindent\textit{Censoring adjustment.}
Mortality follow-up in NHANES is administratively
censored at the closing date of the mortality linkage.
Participants enrolled in more recent survey cycles
therefore have shorter potential follow-up, and changes
in the distribution of participant characteristics
across survey cycles may induce dependence between
the censoring time and the target covariates.
Indeed, fitting a Cox regression model for the censoring
time given $X$ over $[0,\tau]$ to the entire analysis
pool yields a likelihood ratio statistic of 704.6
with 7 degrees of freedom ($p<0.001$).

To account for covariate-dependent censoring, we estimate
$G(t\mid X)$ using a Cox regression model for the
censoring time given $X$.
The censoring model is fitted to the labelled sample
in each random partition and to the entire analysis
pool when constructing the reference estimate.
Although censoring is administrative, pooling participants
across survey cycles may induce dependence between the
event and censoring times through secular changes in
mortality risk. Our analysis assumes that conditioning
on the target covariates adequately accounts for such
dependence.

Since our primary objective is to evaluate the
performance of the proposed method rather than to
obtain nationally representative estimates, we do
not incorporate the NHANES survey weights.
The resulting regression estimand therefore pertains
to the underlying analysis population rather than
the US population.

\subsection{Results}

Across the 500 random partitions, the estimates from
all methods are centred near the corresponding full-pool
reference estimates, with absolute empirical bias less
than 0.13 empirical standard deviations for every
regression coefficient.

\begin{table}[!htbp]
\tbl{Mean squared error ratios relative to the
labelled-only IPCW estimator in the NHANES analysis
over 500 random partitions}{%
\begin{tabular*}{\textwidth}{@{}l@{\extracolsep{\fill}}c@{}}
\toprule
Method & Median (range) \\
\midrule
\multicolumn{2}{@{}l}{\textit{Predictions based on
participant characteristics}} \\
\quad Luna
& 1.03 (1.01--1.05) \\
\quad gpt-4.1-nano
& 1.01 (0.99--1.04) \\
\quad Joint
& 1.02 (1.00--1.05) \\
\addlinespace
\multicolumn{2}{@{}l}{\textit{Luna with additional
auxiliary information}} \\
\quad $\sigma=10$
& 1.16 (1.09--1.24) \\
\quad $\sigma=5$
& 1.32 (1.24--1.45) \\
\quad $\sigma=1$
& 1.44 (1.40--1.60) \\
\addlinespace
\multicolumn{2}{@{}l}{\textit{Luna with additional
auxiliary information, jointly with Luna and gpt-4.1-nano}} \\
\quad $\sigma=10$
& 1.15 (1.08--1.19) \\
\quad $\sigma=5$
& 1.34 (1.25--1.42) \\
\quad $\sigma=1$
& 1.52 (1.45--1.64) \\
\bottomrule
\end{tabular*}}
\label{tab:nhanes}
\begin{tabnote}
Entries give the median and range of the MSE ratios
across the seven regression coefficients.
All estimators use conditional censoring weights
estimated from a Cox model for the censoring time
given $X$.
The scenarios indexed by $\sigma$ are described
in Section~\ref{subsec:data-design}.
In the last block, the predictions from Luna with
additional auxiliary information are used jointly
with the predictions from Luna and gpt-4.1-nano based
on participant characteristics alone.
NHANES, National Health and Nutrition Examination Survey.
IPCW, inverse probability of censoring weighted.
Luna, GPT-6 Luna.
\end{tabnote}
\end{table}

Table~\ref{tab:nhanes} summarises the MSE ratios across
the seven regression coefficients.
Using routinely available participant characteristics,
the median MSE ratios are 1.03 and 1.01 for the estimators
based on predictions from Luna and gpt-4.1-nano,
respectively, indicating modest improvements over the
labelled-only IPCW estimator.
Jointly incorporating predictions from both LLMs yields
a median MSE ratio of 1.02, comparable to that based on
Luna alone, indicating that incorporating the less
informative predictions from gpt-4.1-nano incurs little
loss of efficiency.

Substantially greater gains are observed when Luna is
provided with the artificially generated auxiliary
information described in Section~\ref{subsec:data-design}.
For $\sigma=1$, $5$ and $10$, the median MSE ratios are
1.44, 1.32 and 1.16, respectively.
The gains increase as the degree of perturbation of
the auxiliary information decreases, and even with
$\sigma=10$, the gains exceed those obtained using
Luna with participant characteristics alone.
These findings are consistent with our theoretical
characterisation in Section~\ref{subsec:gain},
which highlights the importance of informative
auxiliary predictions for improving estimation
efficiency.

In practice, the relative informativeness of different
sets of predictions is unknown in advance.
Jointly incorporating the predictions from Luna with
additional auxiliary information and the two sets of
predictions based on participant characteristics alone
yields median MSE ratios of 1.52, 1.34 and 1.15 for
$\sigma=1$, $5$ and $10$, respectively.
These ratios are comparable to or greater than those
obtained using the predictions from Luna with additional
auxiliary information alone, the most informative set
of predictions for each value of $\sigma$.
For $\sigma=1$, the median MSE ratio increases from
1.44 to 1.52, suggesting that the predictions based on
participant characteristics alone, although much less
informative on their own, may provide complementary
information for estimating the target parameter.
These findings are consistent with
Corollary~\ref{cor:adaptivity}, which establishes that,
under optimal weighting, the joint estimator is
asymptotically at least as efficient as the estimator
based on any subset of the predictions.
This illustrates how the proposed method adaptively
combines multiple, potentially dependent predictions
of varying quality without requiring prior selection
among them.

Taken together, these results illustrate the potential
of leveraging LLM-generated survival predictions to
improve statistical efficiency in Cox regression.
Although the gains obtained using routinely available
participant characteristics are modest, substantially
greater gains may be achievable when more informative
auxiliary data are available to the LLMs, without
requiring such information to be incorporated into
the target regression model.

\section{Discussion}
\label{sec:discussion}

We have developed a robust and safe prediction-assisted
estimation framework for Cox regression with right-censored
outcomes under potential model misspecification.
By adopting a censoring-independent regression estimand
and augmenting the corresponding labelled-only IPCW
score with prediction-based auxiliary scores, the proposed
method exploits black-box predictions to improve
statistical efficiency without altering the target
regression estimand or compromising asymptotic
inferential validity.
The adaptive weighting of multiple, potentially dependent
predictions protects against asymptotic efficiency loss
regardless of prediction quality.
Our theoretical development further characterises the
sources of efficiency gains in terms of the underlying
conditional hazards and clarifies the role of censoring
in their interpretation.

An important implication of our theoretical and empirical
findings is that the usefulness of auxiliary predictions
for statistical inference depends not only on their
predictive accuracy but also on the regression question
of scientific interest.
In particular, incorporating prognostic information
beyond the target covariates can create considerable
opportunities for efficiency improvement without
requiring such information to enter the target regression
model.
Our NHANES analyses illustrate this potential using
LLM-generated survival predictions.
Although the gains obtained using routinely available
participant characteristics are modest, substantially
greater gains are observed when more informative
auxiliary information is supplied to the LLM.
Combining the resulting predictions with those based on
participant characteristics alone yields efficiency
gains comparable to or greater than those obtained
using the most informative set of predictions alone,
without requiring prior selection among them.
These findings suggest that the increasing availability
of rich structured and unstructured biomedical data,
together with advances in prediction tools, may offer
substantial opportunities for improving statistical
efficiency in survival regression.

Our current development assumes conditionally independent
censoring given the target covariates and consistent
estimation of the corresponding censoring survival
function. In practice, additional covariates not included
in the target regression model may be needed to account
for dependent censoring. Extending the proposed framework
to allow different sets of covariates for defining the
target regression estimand and adjusting for censoring
would provide greater flexibility in applications.

Another important consideration is the assumed
exchangeability of the labelled and unlabelled samples.
When this assumption fails, the auxiliary contrasts
may no longer have a zero population limit, potentially
altering the target estimand. Extending the proposed
framework to accommodate distributional differences
between the two samples through appropriate reweighting
of the auxiliary scores is a direction for future research.

Although our development focuses on Cox regression,
the proposed prediction-assisted estimation framework
could be extended to other survival regression models,
including additive hazards models, accelerated failure
time models and restricted mean survival time regression.
Extensions to more complex survival data structures,
such as those involving left truncation or competing
risks, are also of interest and warrant further
investigation.

\section*{Declaration of the use of generative AI and AI-assisted technologies}
During the preparation of this work the authors used Claude
(Anthropic) and ChatGPT (OpenAI) in order to improve the clarity and
readability of the manuscript and to assist with code development
and debugging for the simulations, data analysis and accompanying
software. After using these tools the authors reviewed and edited
the content as necessary and take full responsibility for the
content of the publication.

\section*{Acknowledgement}
Li is supported in part by the US National Institutes of Health (P30 CA-16042, UL1TR000124-02, P01AT003960 and R01DK142026) and the US National Science Foundation (IIS-2205441).
Zhao is supported in part by the US National Science Foundation (DMS 2310942, 2610561). 

\section*{Supplementary material}
\label{SM}

\noindent
The Supplementary Material includes the regularity conditions, the first-order representations of the target and auxiliary scores, the Cox model for the censoring time, the identification of the target, the proofs of the results in the main text, the plug-in contributions and the treatment of ties, the consistency of the estimated weight and of the variance estimator, the one-step estimator, additional simulation results, and the construction of auxiliary event times from the predictions of large language models. Code implementing \method{} in \texttt{R} \citep{R:2025} and \texttt{Python}, with documentation and worked examples, is available at \texttt{https://github.com/Larryzza/rspacox}. Its directory \texttt{paper} contains the code that reproduces the simulations and the analysis of the National Health and Nutrition Examination Survey, together with the predictions of the large language models used in the analysis.

\bibliographystyle{biometrika}
\bibliography{references}

\clearpage
\setcounter{section}{0}
\setcounter{equation}{0}
\setcounter{figure}{0}
\setcounter{table}{0}
\setcounter{theorem}{0}
\setcounter{lemma}{0}
\setcounter{corollary}{0}
\setcounter{proposition}{0}
\setcounter{condition}{0}
\setcounter{remark}{0}
\setcounter{algo}{0}
\renewcommand\thesection{S\arabic{section}}
\renewcommand\theequation{S\arabic{equation}}
\renewcommand\thefigure{S\arabic{figure}}
\renewcommand\thetable{S\arabic{table}}
\renewcommand\thetheorem{S\arabic{theorem}}
\renewcommand\thelemma{S\arabic{lemma}}
\renewcommand\thecorollary{S\arabic{corollary}}
\renewcommand\theproposition{S\arabic{proposition}}
\renewcommand\thecondition{S\arabic{condition}}
\renewcommand\theremark{S\arabic{remark}}
\renewcommand\thealgo{S\arabic{algo}}

\begin{center}
{\Large Supplementary material for ``\PaperTitle''}
\end{center}

\section{Regularity conditions}
\label{supp:conditions}

Throughout the Supplementary Material, $\|\cdot\|$ denotes the Euclidean or operator norm, and $o_p$ and $O_p$ refer to $N\to\infty$ with $n/N\to\rho\in(0,1)$, so that $n$, $m$ and $N$ are of the same order.

Let $\Sigma_A$ be the covariance matrix of the auxiliary contributions $\Phi_i$ of Section~\ref{subsec:theory-working} of the main text, evaluated at $\beta_\tau^*$.

\begin{condition}
\label{cond:common}
(a) The target covariates $X$ are bounded. (b) $\pr(\Th_k\ge\tau)>0$ for each $k$. (c) $\Sigma_A$ is positive definite.
\end{condition}

\begin{condition}
\label{cond:working}
(a) $\pr(T\ge\tau)>0$ and $\pr(T\le\tau)>0$. (b) $\Var(X\mid T\ge\tau)$ is positive definite. (c) The equation $\Psi_\tau(\beta)=0$ in \eqref{eq:target-estimand} has a solution.
\end{condition}

Let $\mathcal X$ be the support of $X$. For $i\in\cL$, let $O_i$ denote the observed data of subject $i$, let $N_i^C(t)=I(\Tt_i\le t,\Delta_i=0)$ be the censoring counting process, let $\Lambda_C(t\mid x)$ be the cumulative hazard of $C$ given $X=x$, and let $M_i^C(t)=N_i^C(t)-\int_0^tY_i(u)\,d\Lambda_C(u\mid X_i)$.

\begin{condition}
\label{cond:censoring}
(a) For some $\varepsilon>0$ and every $x\in\mathcal X$, $G(\cdot\mid x)$ is continuous on $[0,\tau]$ and $G(\tau\mid x)\ge\varepsilon$. (b) The estimator $\widehat G$ satisfies
\[
\sup_{t\le\tau,\,x\in\mathcal X}\Big|\widehat G(t\mid x)-G(t\mid x)-\frac1n\sum_{i\in\cL}\chi_i(t,x)\Big|=o_p(n^{-1/2}),
\]
where $\chi_i(t,x)=\int_{[0,\tau)}q(t,x,u,X_i)\,dM_i^C(u)$ for a bounded deterministic function $q$, and $\sup_{t\le\tau,\,x\in\mathcal X}|\widehat G(t\mid x)-G(t\mid x)|=O_p(n^{-1/2})$.
\end{condition}

Condition~\ref{cond:common}(a) is used for both the target and the auxiliary scores, Conditions~\ref{cond:common}(b) and~(c) for the auxiliary scores and the optimal weight, Condition~\ref{cond:working} for the target score of Theorem~\ref{thm:working}, and Condition~\ref{cond:censoring} for its censoring weights. Condition~\ref{cond:working}(c) excludes a monotone likelihood, which arises, for example, when $X$ is binary and one of the two groups has no events in $[0,\tau]$. Condition~\ref{cond:censoring}(b) requires $\widehat G$ to converge uniformly at rate $n^{-1/2}$ and to be uniformly asymptotically linear, with an influence function $\chi_i$ that is a stochastic integral with respect to the censoring martingale. It holds for a Cox model for $C$ given $X$ (Section~\ref{supp:censoring-examples}). Together, Conditions~\ref{cond:common}--\ref{cond:censoring} ensure that $\Psi_\tau$ has a root and is the gradient of a strictly concave function, so that $\beta_\tau^*$ is unique and $\widehat\beta_\cL$ is consistent (Lemma~\ref{lem:identification}). Both the censoring weights and misspecification of the working model break the information identity, so $\Sigma_T\neq-H$ in general and the asymptotic covariance in Theorem~\ref{thm:working} of the main text keeps the sandwich form.

\section{First-order representations}
\label{supp:representations}

This section states the first-order representations used in Section~\ref{subsec:theory-working} of the main text. Lemma~\ref{lem:iid} of the main text consists of the representations in Lemmas~\ref{lem:ipcw-target} and~\ref{lem:aux}. Throughout, the subjects in $\cL\cup\cU$ are independent and identically distributed and the prediction rules are fixed, as in Section~\ref{subsec:data}. Let $F_k$ denote the distribution function of $\Th_k=h_k(X,Z)$. No continuity is required of $F_k$.

For the target score, write $e^T(t)=e^T(\beta_\tau^*,t)$ and let $F_T$ be the distribution function of $T$. Let $w(t,x)=1/G(t\mid x)$ and $w_i(t)=w(t,X_i)$, so that $\widehat w_i(t)$ of Section~\ref{subsec:augmented-working} of the main text estimates $w_i(t)$. Define the working baseline cumulative hazard, the working residual process and its uncensored counterpart
\[
d\Lambda^*(t)=\frac{dF_T(t)}{s^{T,(0)}(\beta_\tau^*,t)},
\qquad
M_i^*(t)=N_i(t)-\int_0^tY_i(u)\exp(X_i^\T\beta_\tau^*)\,d\Lambda^*(u),
\]
\[
M^{*,T}(t)=N^T(t)-\int_0^tY^T(u)\exp(X^\T\beta_\tau^*)\,d\Lambda^*(u).
\]
Let $\chi_i$ be the influence function of $\widehat G$ in Condition~\ref{cond:censoring}. The target contribution is
\begin{equation}
\begin{aligned}
\phit_i&=\phi_i+\phi_i^G,
\qquad
\phi_i=\int_0^\tau\{X_i-e^T(t)\}\,w_i(t)\,dM_i^*(t),
\qquad
\Sigma_T=\Var(\phit_i),\\
\phi_i^G&=-\E\left[\int_0^\tau\frac{\{X-e^T(t)\}\,\chi_i(t,X)}{G(t\mid X)}\,dM^{*,T}(t)\,\Big|\,O_i\right],
\end{aligned}
\label{eq:target-if}
\end{equation}
where $(X,T)$ in the conditional expectation is independent of $O_i$.
The first term, $\phi_i$, is the contribution of the IPCW score with known censoring weights. The second, $\phi_i^G$, is the first-order effect of estimating $G$ and is linear in the influence function $\chi_i$.
If \eqref{eq:cox-model} is correctly specified over $[0,\tau]$, then $\Lambda^*=\Lambda_0$ and $\E\{dM^{*,T}(t)\mid X\}=0$, so $\phi_i^G=0$ for every $\chi_i$ and estimating $G$ has no first-order effect.
The limit of the derivative of $U_\cL$ at $\beta_\tau^*$ in Theorem~\ref{thm:working} is
\begin{equation}
H=-\int_0^\tau v^T(\beta_\tau^*,t)\,dF_T(t),
\qquad
v^T=\frac{s^{T,(2)}}{s^{T,(0)}}-(e^T)^{\otimes2}.
\label{eq:H-limit}
\end{equation}

\begin{lemma}[Working-model target score]
\label{lem:ipcw-target}
Under the conditions of Theorem~\ref{thm:working},
\[
U_\cL(\beta_\tau^*)=\frac1n\sum_{i\in\cL}\phit_i+o_p(n^{-1/2}),
\]
with $\phit_i$ as in \eqref{eq:target-if}, and $\partial U_\cL(\beta)/\partial\beta^\T$ converges in probability, uniformly on a neighbourhood of $\beta_\tau^*$, to a continuous limit equal to $H$ at $\beta_\tau^*$.
\end{lemma}

\begin{lemma}[Auxiliary scores]
\label{lem:aux}
Suppose that $X$ is bounded and $\pr(\Th_k\ge\tau)>0$ for each $k$. For $\cA\in\{\cL,\cU\}$ and each $k$,
\[
U_{k,\cA}^{\mathrm{pred}}(\beta_\tau^*)-\Psi_k^{\mathrm{pred}}(\beta_\tau^*)=\frac1{|\cA|}\sum_{i\in\cA}\phi_{ki}+o_p(|\cA|^{-1/2}),
\]
where
\begin{equation}
\begin{aligned}
\phi_{ki}={}&I(\Th_{ki}\le\tau)\big\{X_i-e_k(\beta_\tau^*,\Th_{ki})\big\}-\Psi_k^{\mathrm{pred}}(\beta_\tau^*)\\
&-\int_{[0,\,\Th_{ki}\wedge\tau]}\frac{\exp(X_i^\T\beta_\tau^*)}{s_k^{(0)}(\beta_\tau^*,t)}\big\{X_i-e_k(\beta_\tau^*,t)\big\}\,dF_k(t)
\end{aligned}
\label{eq:aux-if}
\end{equation}
is a bounded mean-zero function of $(X_i,\Th_{ki})$. Moreover, the derivative of $U_{k,\cU}^{\mathrm{pred}}-U_{k,\cL}^{\mathrm{pred}}$ is $o_p(1)$ uniformly on a neighbourhood of $\beta_\tau^*$.
\end{lemma}

The lemma does not use the Cox model, and its proof uses no property of $\beta_\tau^*$, so the expansion holds at every fixed $\beta$, with $\beta_\tau^*$ replaced by $\beta$. The last term of \eqref{eq:aux-if} is the contribution of estimating the risk sets from the predicted times. The integral is over the closed interval, so that an atom of $F_k$ at $\Th_{ki}$ is included, in line with the Breslow method. When $F_k$ is continuous the distinction does not matter. The expansion is centred at $\Psi_k^{\mathrm{pred}}(\beta_\tau^*)$, which is generally nonzero, and this term cancels between the two samples in the augmented estimating functions.

\subsection{Cox model for the censoring time}
\label{supp:censoring-examples}

Suppose that, on $[0,\tau]$, $\lambda_C(t\mid X)=\lambda_{C0}(t)\exp(\gamma^\T X)$ with $\Lambda_{C0}$ continuous, so that $G(t\mid x)=\exp\{-\Lambda_{C0}(t)\exp(\gamma^\T x)\}$ and $dM_i^C(u)=dN_i^C(u)-Y_i(u)\exp(\gamma^\T X_i)\,d\Lambda_{C0}(u)$. Let $\widehat\gamma$ and the Breslow estimator $\widehat\Lambda_{C0}$ be fitted on $\cL$ with the censorings in $[0,\tau)$ as events, and let $\widehat G(t\mid x)=\exp\{-\widehat\Lambda_{C0}(t-)\exp(\widehat\gamma^\T x)\}$. Let $s_C^{(r)}(u)=\E\{Y(u)\exp(\gamma^\T X)X^{\otimes r}\}$ for $r=0,1,2$ and $e_C=s_C^{(1)}/s_C^{(0)}$, and suppose that $I_C=\int_0^\tau\{s_C^{(2)}/s_C^{(0)}-e_C^{\otimes2}\}s_C^{(0)}\,d\Lambda_{C0}$ is positive definite. The martingale representations in the proofs of Theorems~3.2 and~3.4 of \citet{andersen1982} and of Theorems~VII.2.2 and~VII.2.3 of \citet{andersen1993statistical}, together with the delta method, give the expansion in Condition~\ref{cond:censoring}(b) with
\[
\begin{aligned}
\chi_i(t,x)={}&-G(t\mid x)\exp(\gamma^\T x)\bigg[\int_{[0,t)}\frac{dM_i^C(u)}{s_C^{(0)}(u)}\\
&+\Big\{\Lambda_{C0}(t)x-\int_0^te_C(u)\,d\Lambda_{C0}(u)\Big\}^\T I_C^{-1}\int_{[0,\tau)}\{X_i-e_C(u)\}\,dM_i^C(u)\bigg].
\end{aligned}
\]
Since $X$ is bounded and $s_C^{(0)}(u)\ge\varepsilon\pr(T\ge\tau)\inf_X\exp(\gamma^\T X)>0$ for $u\le\tau$, the function $q$ is bounded. The uniform rate in Condition~\ref{cond:censoring}(b) then follows from the asymptotic normality of $n^{1/2}(\widehat\gamma-\gamma)$ and the weak convergence of $n^{1/2}(\widehat\Lambda_{C0}-\Lambda_{C0})$ on $[0,\tau]$ \citep[Theorem~VII.2.2 and Corollary~VII.2.4]{andersen1993statistical}. Inserting $\chi_i$ into \eqref{eq:target-if} and changing the order of integration gives
\begin{equation}
\begin{aligned}
\phi_i^G={}&\int_{[0,\tau)}\frac{\kappa_C(u)}{s_C^{(0)}(u)}\,dM_i^C(u)\\
&+\Big\{B_C-\int_0^\tau\kappa_C(u)e_C(u)^\T\,d\Lambda_{C0}(u)\Big\}I_C^{-1}\int_{[0,\tau)}\{X_i-e_C(u)\}\,dM_i^C(u),
\end{aligned}
\label{eq:psi-cox}
\end{equation}
where
\[
\begin{aligned}
\kappa_C(u)&=\E\Big[\int_{(u,\tau]}\{X-e^T(t)\}\exp(\gamma^\T X)\,dM^{*,T}(t)\Big],\\
B_C&=\E\Big[\int_0^\tau\Lambda_{C0}(t)\exp(\gamma^\T X)\{X-e^T(t)\}X^\T\,dM^{*,T}(t)\Big].
\end{aligned}
\]
Without covariates in the censoring model, $\widehat G$ has the same influence function as the reverse Kaplan--Meier estimator, which is therefore also covered, and \eqref{eq:psi-cox} reduces to its first term with $\gamma=0$.

\subsection{Proofs}

We prove Lemma~\ref{lem:aux} first, because the proof of Lemma~\ref{lem:ipcw-target} uses parts of it.

\begin{proof}[of Lemma~\ref{lem:aux}]
For continuous $F_k$, the expansion is the representation of the Cox score on $[0,\tau]$ in the Appendix of \citet{linwei1989}, applied to the predicted times without censoring and centred at $\Psi_k^{\mathrm{pred}}(\beta_\tau^*)$. Rules that return rounded probabilities produce tied predicted times, so we give a proof that allows ties.

Fix $k$ and $\cA$, write $a=|\cA|$, and suppress $k$ and $\beta_\tau^*$ from the notation, so that $S^{(r)}(t)=S_{k,\cA}^{(r)}(\beta_\tau^*,t)$, $s^{(r)}(t)=s_k^{(r)}(\beta_\tau^*,t)$, $e=e_k(\beta_\tau^*,\cdot)$ and $\overline X=\overline X_{k,\cA}(\beta_\tau^*,\cdot)$. Write $I_i=I(\Th_i\le\tau)$.

The centred score decomposes as
\[
U_{k,\cA}^{\mathrm{pred}}(\beta_\tau^*)-\Psi_k^{\mathrm{pred}}(\beta_\tau^*)
=\frac1a\sum_{i\in\cA}\Big[I_i\{X_i-e(\Th_i)\}-\Psi_k^{\mathrm{pred}}(\beta_\tau^*)\Big]
-\frac1a\sum_{i\in\cA}I_i\{\overline X(\Th_i)-e(\Th_i)\}.
\]
The first term is an average of independent bounded mean-zero vectors.

Next, we linearize the risk-set ratio. The classes $\{I(\Th\ge t)\exp(X^\T\beta_\tau^*)X^{\otimes r}:0\le t\le\tau\}$ are products of a class of monotone indicators with a fixed bounded function, hence Donsker \citep[Chapter~19]{vandervaart1998asymptotic}, so $\sup_{t\le\tau}\|S^{(r)}(t)-s^{(r)}(t)\|=O_p(a^{-1/2})$. Since $X$ is bounded and $\pr(\Th\ge\tau)>0$, $\inf_{t\le\tau}s^{(0)}(t)>0$, and
\[
\begin{aligned}
\overline X(t)-e(t)&=\frac{S^{(1)}(t)-e(t)S^{(0)}(t)}{s^{(0)}(t)}+R(t),\\
R(t)&=\big\{S^{(1)}(t)-e(t)S^{(0)}(t)\big\}\Big\{\frac1{S^{(0)}(t)}-\frac1{s^{(0)}(t)}\Big\},
\end{aligned}
\]
with $\sup_{t\le\tau}\|R(t)\|=O_p(a^{-1})$. Moreover
\[
\frac{S^{(1)}(t)-e(t)S^{(0)}(t)}{s^{(0)}(t)}=\frac1a\sum_{j\in\cA}\xi_j(t),
\qquad
\xi_j(t)=\frac{I(\Th_j\ge t)\exp(X_j^\T\beta_\tau^*)\{X_j-e(t)\}}{s^{(0)}(t)},
\]
where $\E\{\xi_j(t)\}=0$ for every $t$ by the definition of $e$.

By this linearization, the second term of the decomposition equals
\[
\frac1{a^2}\sum_{i\in\cA}\sum_{j\in\cA}I_i\,\xi_j(\Th_i)+O_p(a^{-1}).
\]
The kernel $\omega(i,j)=I_i\,\xi_j(\Th_i)$ is bounded. For $i\neq j$, its projections are $\E\{\omega(i,j)\mid i\}=I_i\,\E\{\xi_j(t)\}|_{t=\Th_i}=0$ and $\E\{\omega(i,j)\mid j\}=\int_{[0,\tau]}\xi_j(t)\,dF_k(t)$, and $\E\{\omega(i,j)\}=0$. Apart from the $a$ diagonal terms, which contribute $O_p(a^{-1})$ because $\omega$ is bounded, the double sum is $1-a^{-1}$ times the $U$-statistic with the symmetrized kernel $\{\omega(i,j)+\omega(j,i)\}/2$. By Theorem~12.3 of \citet{vandervaart1998asymptotic}, this $U$-statistic equals the sum of the averages of the two projections up to $o_p(a^{-1/2})$, so
\[
\frac1{a^2}\sum_{i,j\in\cA}\omega(i,j)=\frac1a\sum_{j\in\cA}\int_{[0,\tau]}\xi_j(t)\,dF_k(t)+o_p(a^{-1/2}).
\]
Since $\xi_j(t)=0$ for $t>\Th_j$, the integral equals the last term of \eqref{eq:aux-if} with $i$ replaced by $j$. The projection is an expectation over $\Th_i$, so atoms of $F_k$ require no separate treatment. Combining these results gives the stated expansion. Each term of $\phi_{ki}$ is bounded, and $\E(\phi_{ki})=0$ because the first term has mean $\Psi_k^{\mathrm{pred}}(\beta_\tau^*)$ and the integral term has mean $\int_{[0,\tau]}\E\{\xi_j(t)\}\,dF_k(t)=0$.

Finally, the derivative of $U_{k,\cA}^{\mathrm{pred}}(\beta)$ is $-a^{-1}\sum_{i\in\cA}I_iV_{k,\cA}(\beta,\Th_i)$, with $V_{k,\cA}=S_{k,\cA}^{(2)}/S_{k,\cA}^{(0)}-\overline X_{k,\cA}^{\otimes2}$. On a compact neighbourhood $B_0$ of $\beta_\tau^*$, the classes $\{I(\Th_k\ge t)\exp(X^\T\beta)X^{\otimes r}:t\le\tau,\ \beta\in B_0\}$ are products of monotone indicators with functions that are Lipschitz in $\beta$ with a bounded envelope, hence Glivenko--Cantelli \citep[Chapter~19]{vandervaart1998asymptotic}. Since $s_k^{(0)}$ is bounded away from zero on $[0,\tau]\times B_0$, the derivative converges uniformly on $B_0$ to $-\E\{I(\Th_k\le\tau)v_k(\beta,\Th_k)\}$, with $v_k=s_k^{(2)}/s_k^{(0)}-e_k^{\otimes2}$. This limit is the same for $\cA=\cL$ and $\cA=\cU$, so the derivative of $U_{k,\cU}^{\mathrm{pred}}-U_{k,\cL}^{\mathrm{pred}}$ is $o_p(1)$ uniformly on $B_0$.
\end{proof}

\begin{proof}[of Lemma~\ref{lem:ipcw-target}]
Write $\eta_j=X_j^\T\beta_\tau^*$, $s(t)=s^{T,(0)}(\beta_\tau^*,t)$ and $\Delta(t,x)=1/\widehat G(t\mid x)-1/G(t\mid x)$, so that $\widehat w_i(t)=w_i(t)+\Delta(t,X_i)$, and let $c_0$ denote a constant. For weights $v_j(t)$, $j\in\cL$, let $S_\cL^{(r)}[v](\beta,t)$ and $\overline X_\cL[v](\beta,t)$ be the risk-set moments and average of Section~\ref{subsec:augmented-working} of the main text computed with $v_j$ in place of $\widehat w_j$, so that $S_\cL^{w,(r)}=S_\cL^{(r)}[\widehat w]$ and $\overline X_\cL^w=\overline X_\cL[\widehat w]$, and let
\[
\widetilde A[v](t)=\frac1n\sum_{i\in\cL}\int_0^tv_i(u)\,dN_i(u),
\qquad
D[v](t)=\frac1n\sum_{j\in\cL}v_j(t)Y_j(t)\exp(\eta_j)\{X_j-e^T(t)\}.
\]

\emph{Preliminaries.} Since $C\indep T\mid X$ and an event at $t$ is observed exactly when $C\ge t$, $\E\{dN(t)\mid T,X\}=G(t\mid X)\,dN^T(t)$ and $\E\{Y(t)\mid T,X\}=G(t\mid X)Y^T(t)$. Hence $\E\{w(t,X)\,dN(t)\}=dF_T(t)$, $\E\{w(t,X)Y(t)\exp(X^\T\beta)X^{\otimes r}\}=s^{T,(r)}(\beta,t)$ and $\E\{dM^*(t)\mid T,X\}=G(t\mid X)\,dM^{*,T}(t)$. By Condition~\ref{cond:censoring}(a), $w\le1/\varepsilon$, and $\inf_{t\le\tau}s(t)\ge\pr(T\ge\tau)\inf_X\exp(\eta)>0$. Because $G(t\mid x)$ is nonincreasing in $t$, the class $\{w(t,\cdot):t\le\tau\}$ is totally ordered and bounded, so it is Donsker, as is the class of indicators $\{Y(t):t\le\tau\}$, and so are their products with fixed bounded functions \citep[Chapter~19]{vandervaart1998asymptotic}. Hence $D[w]$, which has mean zero because $s^{T,(1)}=e^Ts^{T,(0)}$, satisfies $\sup_{t\le\tau}\|D[w](t)\|=O_p(n^{-1/2})$, and $\sup_{t\le\tau}|S_\cL^{(0)}[w](\beta_\tau^*,t)-s(t)|=O_p(n^{-1/2})$. By Condition~\ref{cond:censoring}(b), $\sup_{t,x}|\widehat G(t\mid x)-G(t\mid x)|=O_p(n^{-1/2})$, so $\widehat G\ge\varepsilon/2$ with probability tending to one and $\sup_{t,x}|\Delta(t,x)|=O_p(n^{-1/2})$. Since $\Delta=-(\widehat G-G)/G^2+(\widehat G-G)^2/(G^2\widehat G)$,
\begin{equation}
\Delta(t,x)=-\frac1n\sum_{k\in\cL}\frac{\chi_k(t,x)}{G(t\mid x)^2}+r_n(t,x),
\qquad
\sup_{t\le\tau,\,x\in\mathcal X}|r_n(t,x)|=o_p(n^{-1/2}).
\label{eq:delta-expansion}
\end{equation}
Each $\chi_k$ is bounded and has mean zero for every $(t,x)$, because $q$ is bounded and $M_k^C$ is a martingale with total variation on $[0,\tau]$ at most $1+\Lambda_C(\tau\mid X_k)\le1-\log\varepsilon$.

\emph{An exact decomposition.} For any weights $v$, $\overline X_\cL[v](\beta_\tau^*,t)-e^T(t)=D[v](t)/S_\cL^{(0)}[v](\beta_\tau^*,t)$. Adding and subtracting $\int_0^\tau D[v]\,dF_T/s=n^{-1}\sum_{j\in\cL}\int_0^\tau v_jY_j\exp(\eta_j)\{X_j-e^T\}\,d\Lambda^*$ in $U_\cL(\beta_\tau^*)=n^{-1}\sum_{i\in\cL}\int_0^\tau\widehat w_i\{X_i-\overline X_\cL[\widehat w]\}\,dN_i$ gives
\[
U_\cL(\beta_\tau^*)=\frac1n\sum_{i\in\cL}\int_0^\tau\widehat w_i(t)\{X_i-e^T(t)\}\,dM_i^*(t)-R_1-R_2,
\]
\[
\begin{aligned}
R_1&=\int_0^\tau\frac{D[\widehat w](t)}{s(t)}\,d\big(\widetilde A[\widehat w]-F_T\big)(t),\\
R_2&=\int_0^\tau D[\widehat w](t)\Big\{\frac1{S_\cL^{(0)}[\widehat w](\beta_\tau^*,t)}-\frac1{s(t)}\Big\}\,d\widetilde A[\widehat w](t).
\end{aligned}
\]

\emph{The leading term.} Since the total variation of $M_i^*$ on $[0,\tau]$ is bounded, \eqref{eq:delta-expansion} gives
\[
\begin{aligned}
\frac1n\sum_{i\in\cL}\int_0^\tau\widehat w_i\{X_i-e^T\}\,dM_i^*
={}&\frac1n\sum_{i\in\cL}\int_0^\tau w_i\{X_i-e^T\}\,dM_i^*\\
&-\frac1{n^2}\sum_{i\in\cL}\sum_{k\in\cL}\omega(O_i,O_k)+o_p(n^{-1/2}),
\end{aligned}
\]
with the bounded kernel $\omega(O_i,O_k)=\int_0^\tau\chi_k(t,X_i)G(t\mid X_i)^{-2}\{X_i-e^T(t)\}\,dM_i^*(t)$. For independent $O_i$ and $O_k$, $\E\{\omega(O_i,O_k)\mid O_i\}=0$, because $\E\{\chi_k(t,x)\}=0$, and
\[
\E\{\omega(O_i,O_k)\mid O_k\}=\E\left[\int_0^\tau\frac{\{X-e^T(t)\}\chi_k(t,X)}{G(t\mid X)}\,dM^{*,T}(t)\,\Big|\,O_k\right]=-\phi_k^G,
\]
by $\E\{dM^*(t)\mid T,X\}=G(t\mid X)\,dM^{*,T}(t)$. By Theorem~12.3 of \citet{vandervaart1998asymptotic}, as in the proof of Lemma~\ref{lem:aux}, the double sum equals the sum of the averages of these two projections up to $o_p(n^{-1/2})$, that is, $n^{-2}\sum_{i,k}\omega(O_i,O_k)=-n^{-1}\sum_k\phi_k^G+o_p(n^{-1/2})$. The leading term therefore equals $n^{-1}\sum_{i\in\cL}\phit_i+o_p(n^{-1/2})$.

\emph{The remainders.} Write $D[\widehat w]=D[w]+D[\Delta]$, where $D[\Delta]$ uses the weights $\Delta(t,X_j)$ and satisfies $\sup_t\|D[\Delta](t)\|\le c_0\sup|\Delta|=O_p(n^{-1/2})$. Similarly, $\sup_t|S_\cL^{(0)}[\widehat w](\beta_\tau^*,t)-s(t)|=O_p(n^{-1/2})$, and $\widetilde A[\widehat w](\tau)\le c_0$ with probability tending to one, so $\|R_2\|=O_p(n^{-1})$. For $R_1$, write $\widetilde A[\widehat w]-F_T=(\widetilde A[w]-F_T)+(\widetilde A[\widehat w]-\widetilde A[w])$, where $\widetilde A[w]-F_T=n^{-1}\sum_{i\in\cL}b_i$ and $b_i(dt)=w_i(t)\,dN_i(t)-dF_T(t)$ is a mean-zero signed measure of bounded total variation. Then $R_1$ is the sum of three terms.
\begin{enumerate}
\item The term $\int_0^\tau s^{-1}D[w]\,d(\widetilde A[w]-F_T)$ equals $n^{-2}\sum_{i,j\in\cL}\int_0^\tau a_j(t)\,b_i(dt)$ with $a_j(t)=w_j(t)Y_j(t)\exp(\eta_j)\{X_j-e^T(t)\}/s(t)$. Since $\E\{a_j(t)\}=0$ for every $t$ and $b_i$ has mean zero, both projections of this bounded kernel vanish, and Theorem~12.3 of \citet{vandervaart1998asymptotic}, as in the proof of Lemma~\ref{lem:aux}, shows that the term is $o_p(n^{-1/2})$.
\item The term $\int_0^\tau s^{-1}D[\widehat w]\,d(\widetilde A[\widehat w]-\widetilde A[w])=n^{-1}\sum_{i\in\cL}\int_0^\tau s(t)^{-1}D[\widehat w](t)\Delta(t,X_i)\,dN_i(t)$ is bounded by $c_0\sup_t\|D[\widehat w](t)\|\sup|\Delta|=O_p(n^{-1})$.
\item In the term $\int_0^\tau s^{-1}D[\Delta]\,d(\widetilde A[w]-F_T)$, replace $\Delta$ by \eqref{eq:delta-expansion}. The contribution of $r_n$ is at most $c_0\sup|r_n|$ times the total variation of $\widetilde A[w]-F_T$, which is $o_p(n^{-1/2})$. The remaining contribution is $-n^{-3}\sum_{i,j,k\in\cL}K(O_i,O_j,O_k)$ with the bounded kernel
\[
K(O_i,O_j,O_k)=\int_0^\tau\chi_k(t,X_j)\,g_j(t)\,b_i(dt),
\qquad
g_j(t)=\frac{Y_j(t)\exp(\eta_j)\{X_j-e^T(t)\}}{G(t\mid X_j)^2s(t)}.
\]
For independent arguments, its conditional expectation given $O_i$ is zero because $\E\{\chi_k(t,x)\}=0$, and given $O_j$ or $O_k$ it is zero because $b_i$ has mean zero and is independent of $(O_j,O_k)$. The tuples with a repeated index contribute $O_p(n^{-1})$, and Theorem~12.3 of \citet{vandervaart1998asymptotic}, applied to the symmetrized kernel of order three, shows that this contribution is $o_p(n^{-1/2})$.
\end{enumerate}
Hence $R_1=o_p(n^{-1/2})$, and $U_\cL(\beta_\tau^*)=n^{-1}\sum_{i\in\cL}\phit_i+o_p(n^{-1/2})$.

\emph{Mean and variance.} By the preliminaries, the first term of $\phit_i$ has mean $\E[\int_0^\tau\{X-e^T\}\,dM^{*,T}]=\Psi_\tau(\beta_\tau^*)-\int_0^\tau(s^{T,(1)}-e^Ts^{T,(0)})\,d\Lambda^*=0$, and $\phi_i^G$ has mean zero because it is linear in $\chi_i$. Both terms are bounded, so $\Sigma_T$ is finite.

\emph{Derivative.} The derivative of $U_\cL$ is $-n^{-1}\sum_{i\in\cL}\int_0^\tau\widehat w_i(t)V_\cL^w(\beta,t)\,dN_i(t)$, with $V_\cL^w$ as in Section~\ref{subsec:theory-working} of the main text. On a compact neighbourhood $B_0$ of $\beta_\tau^*$, the classes $\{w(t,X)Y(t)\exp(X^\T\beta)X^{\otimes r}:t\le\tau,\ \beta\in B_0\}$ are Glivenko--Cantelli, by the preliminaries and the argument in the proof of Lemma~\ref{lem:aux}. Together with $\sup|\Delta|\to0$ in probability, this gives $S_\cL^{(r)}[\widehat w]\to s^{T,(r)}$ uniformly on $[0,\tau]\times B_0$, so the derivative converges uniformly on $B_0$ to $-\int_0^\tau v^T(\beta,t)\,dF_T(t)$, which is continuous in $\beta$ and equals $H$ at $\beta_\tau^*$.
\end{proof}

\section{Identification and consistency of the labelled-only estimator}
\label{supp:identification}

\begin{lemma}
\label{lem:identification}
Under the conditions of Theorem~\ref{thm:working}, $\Psi_\tau$ is the gradient of a strictly concave function on $\mathbb R^p$, so its root $\beta_\tau^*$, which exists by Condition~\ref{cond:working}(c), is unique, $H$ is negative definite, and $\widehat\beta_\cL\to\beta_\tau^*$ in probability.
\end{lemma}

\begin{proof}
We use two facts about a probability distribution $Q$ of a bounded random vector $X$. First, if $Q_\beta$ has density proportional to $\exp(x^\T\beta)$ with respect to $Q$, then $Q_\beta$ and $Q$ are mutually absolutely continuous, so $\Cov_{Q_\beta}(X)$ is positive definite exactly when $\Cov_Q(X)$ is, since either fails only when the distribution is concentrated on a hyperplane. Second, if $Q=\pi Q_1+(1-\pi)Q_2$ with $\pi>0$, then $\Cov_Q(X)\succeq\pi\Cov_{Q_1}(X)$ by the law of total variance.

Let $\ell(\beta)=\E[\int_0^\tau\{X^\T\beta-\log s^{T,(0)}(\beta,t)\}\,dN^T(t)]$, which is finite because $s^{T,(0)}(\beta,t)\ge\pr(T\ge\tau)\inf_X\exp(X^\T\beta)>0$ for $t\le\tau$. Differentiation under the expectation, justified because $X$ is bounded, gives $\nabla\ell=\Psi_\tau$ and $\nabla^2\ell(\beta)=-\int_0^\tau v^T(\beta,t)\,dF_T(t)$. Here $v^T(\beta,t)$ is the covariance of $X$ under the exponential tilt by $\beta$ of the distribution $Q_t$ of $X$ given $T\ge t$. For $t\le\tau$, $Q_t$ is a mixture that gives weight $\pr(T\ge\tau)/\pr(T\ge t)>0$ to the distribution of $X$ given $T\ge\tau$, whose covariance is positive definite. By the two facts, $v^T(\beta,t)$ is positive definite for every $t\le\tau$ and every $\beta$. Since $\pr(T\le\tau)>0$, $\nabla^2\ell(\beta)$ is negative definite for every $\beta$. Hence $\ell$ is strictly concave, $\Psi_\tau$ has at most one root, $\beta_\tau^*$ is that root, and $H=\nabla^2\ell(\beta_\tau^*)$ is negative definite.

For consistency, $U_\cL$ is the gradient of
\[
\ell_n(\beta)=\frac1n\sum_{i\in\cL}\int_0^\tau\Big\{X_i^\T(\beta-\beta_\tau^*)-\log\frac{S_\cL^{w,(0)}(\beta,t)}{S_\cL^{w,(0)}(\beta_\tau^*,t)}\Big\}\,\widehat w_i(t)\,dN_i(t),
\]
which is concave because $\log S_\cL^{w,(0)}(\beta,t)$ is a logarithm of a positively weighted sum of exponentials and hence convex in $\beta$. For each $\beta$, the uniform convergence of $S_\cL^{w,(0)}(\beta,\cdot)$ to $s^{T,(0)}(\beta,\cdot)$ on $[0,\tau]$, which follows as in the derivative step of the proof of Lemma~\ref{lem:ipcw-target}, together with the law of large numbers, gives
\[
\ell_n(\beta)\to\E\left[\int_0^\tau\Big\{X^\T(\beta-\beta_\tau^*)-\log\frac{s^{T,(0)}(\beta,t)}{s^{T,(0)}(\beta_\tau^*,t)}\Big\}\frac{dN(t)}{G(t\mid X)}\right]=\ell(\beta)-\ell(\beta_\tau^*)
\]
in probability, because $\E\{dN(t)\mid T,X\}=G(t\mid X)\,dN^T(t)$. Pointwise convergence in probability of concave functions implies uniform convergence on compact sets, and the maximizers then converge to the unique maximizer of the limit \citep[Theorem~II.1 and Corollary~II.2]{andersen1982}. Since the maximizers of $\ell_n$ are the roots of $U_\cL$, $\widehat\beta_\cL\to\beta_\tau^*$ in probability.

\end{proof}

\section{Proofs of the results in the main text}
\label{supp:proofs}

\begin{proof}[of Lemma~\ref{lem:iid}]
Parts (i) and (ii) are Lemmas~\ref{lem:ipcw-target} and~\ref{lem:aux}.
\end{proof}

\begin{proof}[of Theorem~\ref{thm:working}]
Write $D_n(\beta)=U_\cU^{\mathrm{pred}}(\beta)-U_\cL^{\mathrm{pred}}(\beta)$, so that the augmented estimating function \eqref{eq:augmented-score} is $U_n^{\mathrm{aug}}(\beta;W)=U_\cL(\beta)+W^\T D_n(\beta)$. By Lemma~\ref{lem:ipcw-target}, $U_\cL(\beta_\tau^*)=n^{-1}\sum_{i\in\cL}\phit_i+o_p(n^{-1/2})$, and the derivative of $U_\cL$ converges in probability, uniformly on a neighbourhood $B_0$ of $\beta_\tau^*$, to a continuous limit $H(\beta)$ with $H(\beta_\tau^*)=H$, which is nonsingular by Lemma~\ref{lem:identification}. Lemma~\ref{lem:aux} applies at $\beta_\tau^*$, because $X$ is bounded and $\pr(\Th_k\ge\tau)>0$.

\emph{Expansion at $\beta_\tau^*$.} By Lemma~\ref{lem:aux} applied to $\cL$ and to $\cU$, and since $\Psi_k^{\mathrm{pred}}(\beta_\tau^*)$ is the same in the two samples,
\[
D_n(\beta_\tau^*)=\frac1m\sum_{i\in\cU}\Phi_i-\frac1n\sum_{i\in\cL}\Phi_i+o_p(n^{-1/2}).
\]
Together with Lemma~\ref{lem:ipcw-target}, for every fixed $W$,
\[
U_n^{\mathrm{aug}}(\beta_\tau^*;W)=\frac1n\sum_{i\in\cL}\big(\phit_i-W^\T\Phi_i\big)+\frac1m\sum_{i\in\cU}W^\T\Phi_i+o_p(n^{-1/2}).
\]
The two sums are independent averages of independent and identically distributed mean-zero vectors with finite covariance matrices, so by the central limit theorem $\sqrt n\,U_n^{\mathrm{aug}}(\beta_\tau^*;W)\to N\{0,V(W)\}$ in distribution, where
\[
V(W)=\Var\big(\phit-W^\T\Phi\big)+\lim_{N\to\infty}\frac nm\,W^\T\Sigma_AW
=\Sigma_T-\Gamma^\T W-W^\T\Gamma+\Big(1+\frac{\rho}{1-\rho}\Big)W^\T\Sigma_AW .
\]

\emph{Root and linearization.} By Lemma~\ref{lem:ipcw-target} and the last statement of Lemma~\ref{lem:aux}, $\sup_{\beta\in B_0}\|\partial U_n^{\mathrm{aug}}(\beta;W)/\partial\beta^\T-H(\beta)\|\to0$ in probability, where $H$ is continuous and $H(\beta_\tau^*)$ is nonsingular. Since $U_n^{\mathrm{aug}}(\beta_\tau^*;W)=O_p(n^{-1/2})$, with probability tending to one $U_n^{\mathrm{aug}}(\cdot\,;W)$ has a unique root $\widehat\beta(W)$ in a neighbourhood of $\beta_\tau^*$, and $\widehat\beta(W)\to\beta_\tau^*$ in probability, by the inverse-function argument of \citet{foutz1977} and of the proof of Theorem~5.42 in \citet{vandervaart1998asymptotic}, which uses only the uniform convergence of the derivative near $\beta_\tau^*$. A mean-value expansion of each component of $U_n^{\mathrm{aug}}$ gives $0=U_n^{\mathrm{aug}}(\beta_\tau^*;W)+\dot U_n\{\widehat\beta(W)-\beta_\tau^*\}$, where the rows of $\dot U_n$ are rows of $\partial U_n^{\mathrm{aug}}/\partial\beta^\T$ evaluated at points between $\widehat\beta(W)$ and $\beta_\tau^*$. Hence $\dot U_n\to H$ in probability, and
\[
\sqrt n\{\widehat\beta(W)-\beta_\tau^*\}=-H^{-1}\sqrt n\,U_n^{\mathrm{aug}}(\beta_\tau^*;W)+o_p(1),
\]
which proves part (i).

\emph{Optimal weight.} Write $c=1/(1-\rho)$, so that $W^{\mathrm{opt}}=c^{-1}\Sigma_A^{-1}\Gamma$. Then
\[
c\big(W-W^{\mathrm{opt}}\big)^\T\Sigma_A\big(W-W^{\mathrm{opt}}\big)=cW^\T\Sigma_AW-W^\T\Gamma-\Gamma^\T W+c^{-1}\Gamma^\T\Sigma_A^{-1}\Gamma,
\]
so
\begin{equation}
V(W)=V(W^{\mathrm{opt}})+c\big(W-W^{\mathrm{opt}}\big)^\T\Sigma_A\big(W-W^{\mathrm{opt}}\big),
\qquad
V(W^{\mathrm{opt}})=\Sigma_T-c^{-1}\Gamma^\T\Sigma_A^{-1}\Gamma .
\label{eq:V-decomp}
\end{equation}
The second term of $V(W)$ in \eqref{eq:V-decomp} is positive semidefinite, and the congruence $A\mapsto H^{-1}AH^{-\T}$ preserves the positive semidefinite order, so $W^{\mathrm{opt}}$ minimizes the asymptotic covariance in part (i).

\emph{Safety.} Taking $W=0$ in part (i) gives the asymptotic covariance $H^{-1}\Sigma_T H^{-\T}$ of the labelled-only estimator $\widehat\beta_\cL$, and $V(W^{\mathrm{opt}})\preceq\Sigma_T$ follows from \eqref{eq:V-decomp}. Since $\Sigma_A^{-1}$ is positive definite, equality holds if and only if $\Gamma=0$. This proves part (ii).

\emph{Estimated weight.} For every $\beta$, $U_n^{\mathrm{aug}}(\beta;\widehat W)-U_n^{\mathrm{aug}}(\beta;W^{\mathrm{opt}})=(\widehat W-W^{\mathrm{opt}})^\T D_n(\beta)$. Since $D_n(\beta_\tau^*)=O_p(n^{-1/2})$, this difference is $o_p(n^{-1/2})$ at $\beta_\tau^*$. Since $\widehat W=O_p(1)$, the derivative of $U_n^{\mathrm{aug}}(\cdot\,;\widehat W)$ also converges to $H(\beta)$ uniformly in $\beta\in B_0$. Repeating the linearization with $\widehat W$ gives $\sqrt n\{\widehat\beta(\widehat W)-\beta_\tau^*\}=-H^{-1}\sqrt n\,U_n^{\mathrm{aug}}(\beta_\tau^*;W^{\mathrm{opt}})+o_p(1)$, so that $\sqrt n\{\widehat\beta(\widehat W)-\widehat\beta(W^{\mathrm{opt}})\}\to0$ in probability by the expansion of $\widehat\beta(W^{\mathrm{opt}})$ in part (i). Hence $\widehat\beta(\widehat W)$ has the limiting distribution of part (i) with $W=W^{\mathrm{opt}}$, which proves part (iii). The argument uses only the consistency of $\widehat W$ and the linearity of $U_n^{\mathrm{aug}}$ in $W$, so $\widehat W$ may be computed from the same data as $U_n^{\mathrm{aug}}$.
\end{proof}

\begin{proof}[of Corollary~\ref{cor:adaptivity}]
Let $\Phi_i'$ be the auxiliary contributions of the larger collection, and let $\Sigma_A'$, $\Gamma'$ and $V'$ be the corresponding quantities in Theorem~\ref{thm:working}. Let $S$ be the matrix that selects from $\Phi_i'$ the blocks of the smaller collection, so that $\Phi_i=S\Phi_i'$, $\Sigma_A=S\Sigma_A'S^\T$ and $\Gamma=S\Gamma'$. For every weight matrix $W$ of the smaller collection, $W^\T\Phi_i=(S^\T W)^\T\Phi_i'$, and substituting these identities into $V(W)$ gives $V'(S^\T W)=V(W)$. By Theorem~\ref{thm:working}(ii) applied to the larger collection, $V'(W'^{\mathrm{opt}})\preceq V'(S^\T W^{\mathrm{opt}})=V(W^{\mathrm{opt}})$, and the congruence $A\mapsto H^{-1}AH^{-\T}$ preserves this order.
\end{proof}

\begin{proof}[of Proposition~\ref{prop:gain}]
Let $\mathcal V$ be $(T,X)$ or $(T,X,Z)$, and suppose that the conditional distribution of $C$ given $\mathcal V$ depends only on $X$. This holds for $\mathcal V=(T,X)$ under the conditions of Theorem~\ref{thm:working}, and for $\mathcal V=(T,X,Z)$ under the additional condition of (ii). We first show that $\E(\phit\mid\mathcal V)=\phi^T$. Conditionally on $\mathcal V$, $\E\{dN(t)\mid\mathcal V\}=G(t\mid X)\,dN^T(t)$ and $\E\{Y(t)\mid\mathcal V\}=G(t\mid X)Y^T(t)$. The first term of $\phit$ therefore has conditional mean
\[
\int_0^\tau\{X-e^T(t)\}\,dN^T(t)-\int_0^\tau\{X-e^T(t)\}Y^T(t)\exp(X^\T\beta_\tau^*)\,d\Lambda^*(t)=\phi^T.
\]
Given $\mathcal V$, the censoring counting process $N^C$ jumps at $C$ when $C<T$, and its compensator is $\int_0^tI(T>u)\,I(C\ge u)\,d\Lambda_C(u\mid X)$. This differs from $\int_0^tY(u)\,d\Lambda_C(u\mid X)$ only at $u=T$, which carries no mass in $[0,\tau)$, because $G(\cdot\mid X)$ is continuous on $[0,\tau]$ by Condition~\ref{cond:censoring}(a). By Condition~\ref{cond:censoring}(b) and \eqref{eq:target-if}, $\phi^G$ is the integral over $[0,\tau)$ of a bounded function of $(u,X)$ against the censoring martingale, so it has conditional mean zero given $\mathcal V$, which proves $\E(\phit\mid\mathcal V)=\phi^T$.

(i) Take $\mathcal V=(T,X)$. Then $\E(\phit\mid X)=\E(\phi^T\mid X)$, and $\E\{dN^T(t)\mid X\}=S(t\mid X)\,d\Lambda(t\mid X)$ and $\E\{Y^T(t)\mid X\}=S(t\mid X)$ give \eqref{eq:conditional-target-X}. If model \eqref{eq:cox-model} is correctly specified on $[0,\tau]$, so that $d\Lambda(t\mid X)=\exp(X^\T\beta^*)\,d\Lambda_0(t)$ there, then $\beta_\tau^*=\beta^*$ by Section~\ref{subsec:estimand-working} of the main text and Lemma~\ref{lem:identification}. Moreover $dF_T(t)=\E\{S(t\mid X)\exp(X^\T\beta^*)\}\,d\Lambda_0(t)=s^{T,(0)}(\beta^*,t)\,d\Lambda_0(t)$, so $\Lambda^*=\Lambda_0$ on $[0,\tau]$, and the integrand vanishes.

(ii) Take $\mathcal V=(T,X,Z)$. Then $\E(\phit\mid T,X,Z)=\phi^T$, and conditioning on $(X,Z)$ as in (i) gives \eqref{eq:conditional-target-XZ}. Since $\Phi$ is a function of $(X,Z)$ with mean zero, $\Gamma=\E\{\Phi\,\E(\phit\mid X,Z)^\T\}=\E\{\Phi\,(\phi^T)^\T\}=\Cov(\Phi,\phi^T)$.

(iii) Since $\E\{\E(\phit\mid X,Z)\mid X\}=\E(\phit\mid X)$, $\E(\nu_Z\mid X)=0$, so $\nu_Z$ is uncorrelated with every function of $X$, and $\nu=\nu_X+\nu_Z=\E(\phit\mid X,Z)$ satisfies $\Var(\nu)=\Var(\nu_X)+\Var(\nu_Z)$. Because $\Phi$ is a function of $(X,Z)$ with mean zero, $\Gamma=\E(\Phi\nu^\T)$, so $\Gamma^\T\Sigma_A^{-1}\Phi$ is the linear projection of $\nu$ on $\Phi$, and its residual is uncorrelated with $\Phi$. Hence
\[
\Var(\nu)=\Gamma^\T\Sigma_A^{-1}\Gamma+\Var\big(\nu-\Gamma^\T\Sigma_A^{-1}\Phi\big)\succeq\Gamma^\T\Sigma_A^{-1}\Gamma.
\]
If every prediction rule depends on $X$ alone, then $\Phi$ is a function of $X$ and $\Gamma=\E(\Phi\nu_X^\T)$, and the same argument with $\nu_X$ in place of $\nu$ gives $\Gamma^\T\Sigma_A^{-1}\Gamma\preceq\Var(\nu_X)$. Under the condition of (ii), if $T\indep Z\mid X$, then $S(t\mid X,Z)=S(t\mid X)$ and $\Lambda(t\mid X,Z)=\Lambda(t\mid X)$, so \eqref{eq:conditional-target-XZ} coincides with \eqref{eq:conditional-target-X} and $\nu_Z=0$.

The bound is sharp. If $h_k(X,Z)=T$ for some $k$, then $s_k^{(r)}=s^{T,(r)}$, $F_k=F_T$ and $\Psi_k^{\mathrm{pred}}(\beta_\tau^*)=\Psi_\tau(\beta_\tau^*)=0$, so \eqref{eq:aux-if} gives $\phi_k=\phi^T$. Under the condition of (ii), $\nu=\E(\phi^T\mid X,Z)=\phi^T$, because $T$ is then a function of $(X,Z)$. Hence $\nu$ is a linear combination of $\Phi$, the residual of its projection on $\Phi$ vanishes, and equality holds.
\end{proof}

\begin{remark}
\label{rem:gain-z-censoring}
Proposition~\ref{prop:gain}(ii) requires $C\indep(T,Z)\mid X$. Suppose instead that, in addition to the conditions of Theorem~\ref{thm:working}, $C\indep T\mid(X,Z)$, so that censoring may depend on $Z$, for example through components of $Z$ that affect $C$ but not $T$. Let $G(t\mid x,z)=\pr(C\ge t\mid X=x,Z=z)$, continuous in $t$ on $[0,\tau]$, let $\Lambda_C(t\mid x,z)$ be the corresponding cumulative hazard, and let $r(t\mid X,Z)=G(t\mid X,Z)/G(t\mid X)$. By Condition~\ref{cond:censoring}(b) and \eqref{eq:target-if}, $\phi^G=\int_{[0,\tau)}\xi(u,X)\,dM^C(u)$, where
\[
\xi(u,x')=-\E\left[\int_0^\tau\frac{\{X-e^T(t)\}\,q(t,X,u,x')}{G(t\mid X)}\,dM^{*,T}(t)\right]
\]
is a bounded deterministic function. Then
\begin{equation}
\begin{aligned}
\E(\phit\mid X,Z)={}&\int_0^\tau\{X-e^T(t)\}\,r(t\mid X,Z)\,S(t\mid X,Z)\Big\{d\Lambda(t\mid X,Z)-\exp(X^\T\beta_\tau^*)\,d\Lambda^*(t)\Big\}\\
&+\int_{[0,\tau)}\xi(u,X)\,S(u\mid X,Z)\,G(u\mid X,Z)\Big\{d\Lambda_C(u\mid X,Z)-d\Lambda_C(u\mid X)\Big\}.
\end{aligned}
\label{eq:mu-ipcw-z}
\end{equation}
If censoring does not depend on $Z$ given $X$, then $r\equiv1$, the second term vanishes and \eqref{eq:mu-ipcw-z} reduces to \eqref{eq:conditional-target-XZ}. The first two conclusions of Proposition~\ref{prop:gain}(iii) use only the conditions of Theorem~\ref{thm:working} and are unchanged. If $T\indep Z\mid X$, both terms of \eqref{eq:mu-ipcw-z} still depend on $Z$ through censoring, so $\nu_Z$ need not vanish under misspecification. If model~\eqref{eq:cox-model} is correctly specified on $[0,\tau]$, then $\xi\equiv0$ and
\[
\E(\phit\mid X,Z)=\int_0^\tau\{X-e^T(t)\}\,r(t\mid X,Z)\,S(t\mid X,Z)\big\{d\Lambda(t\mid X,Z)-d\Lambda(t\mid X)\big\},
\]
which vanishes when $Z$ carries no information about the hazard of $T$ beyond $X$.
\end{remark}

\begin{proof}[of \eqref{eq:mu-ipcw-z}]
Since $C\indep T\mid(X,Z)$ and an event at $t$ is observed exactly when $C\ge t$, $\E\{dN(t)\mid T,X,Z\}=G(t\mid X,Z)\,dN^T(t)$ and $\E\{Y(t)\mid T,X,Z\}=G(t\mid X,Z)Y^T(t)$. Given $(T,X,Z)$, the first term of $\phit$ therefore has conditional mean $\int_0^\tau\{X-e^T(t)\}\,r(t\mid X,Z)\,dM^{*,T}(t)$, and $\E\{dN^T(t)\mid X,Z\}=S(t\mid X,Z)\,d\Lambda(t\mid X,Z)$ and $\E\{Y^T(t)\mid X,Z\}=S(t\mid X,Z)$ give the first term of \eqref{eq:mu-ipcw-z}.

The representation of $\phi^G$ follows by inserting $\chi(t,x)=\int_{[0,\tau)}q(t,x,u,X)\,dM^C(u)$ into \eqref{eq:target-if} and changing the order of integration, which is justified because $q$ and $X$ are bounded and $M^{*,T}$ has bounded variation on $[0,\tau]$. Given $(T,X,Z)$, the censoring counting process $N^C$ has compensator $\int_0^tI(T>u)\,I(C\ge u)\,d\Lambda_C(u\mid X,Z)$, whereas $M^C$ subtracts $\int_0^tY(u)\,d\Lambda_C(u\mid X)$. Both $\Lambda_C(\cdot\mid X,Z)$ and $\Lambda_C(\cdot\mid X)$ are continuous on $[0,\tau]$, so $I(T>u)$ may be replaced by $Y^T(u)$, and for $u<\tau$,
\[
\E\{dM^C(u)\mid T,X,Z\}=Y^T(u)\,G(u\mid X,Z)\big\{d\Lambda_C(u\mid X,Z)-d\Lambda_C(u\mid X)\big\}.
\]
Integrating $\xi(u,X)$ against this and conditioning on $(X,Z)$ gives the second term.

If model~\eqref{eq:cox-model} is correctly specified on $[0,\tau]$, then $\Lambda^*=\Lambda_0$ by the proof of Proposition~\ref{prop:gain}(i), so that $\exp(X^\T\beta_\tau^*)\,d\Lambda^*(t)=d\Lambda(t\mid X)$ and $\E\{dM^{*,T}(t)\mid X\}=0$ for $t\le\tau$. Hence $\xi\equiv0$ by its definition.
\end{proof}

\section{Plug-in contributions}
\label{supp:contributions}

\paragraph{Plug-in auxiliary contributions.}
The estimated weight uses the formulas below evaluated at the labelled-only estimator, and the variance estimator uses them evaluated at the final estimate. Let $\cP=\cL\cup\cU$. For rule $k$ and $i\in\cP$, let $D_{ki}(\beta)=I(\Th_{ki}\le\tau)\{X_i-\overline X_{k,\cP}(\beta,\Th_{ki})\}$ and
\[
\begin{aligned}
\widehat\phi_{ki}(\beta)={}&D_{ki}(\beta)-\frac1{|\cP|}\sum_{j\in\cP}D_{kj}(\beta)\\
&-\sum_{j\in\cP}I(\Th_{kj}\le\tau)\frac{I(\Th_{ki}\ge\Th_{kj})\exp(X_i^\T\beta)}{\sum_{l\in\cP}I(\Th_{kl}\ge\Th_{kj})\exp(X_l^\T\beta)}\big\{X_i-\overline X_{k,\cP}(\beta,\Th_{kj})\big\},
\end{aligned}
\]
which is \eqref{eq:aux-if} with $F_k$, $s_k^{(0)}$, $e_k$ and $\Psi_k^{\mathrm{pred}}$ replaced by their empirical counterparts on $\cP$. Then $\widehat\Phi_i=(\widehat\phi_{1i}^\T,\ldots,\widehat\phi_{Ki}^\T)^\T$.

\paragraph{Plug-in target contributions.}
On $\cL$, let $\widehat\Lambda(\beta,t)=\int_0^tS_\cL^{w,(0)}(\beta,u)^{-1}\,n^{-1}\sum_{j\in\cL}\widehat w_j(u)\,dN_j(u)$ be the weighted Breslow estimator and $d\widehat M_i(\beta,t)=dN_i(t)-Y_i(t)\exp(X_i^\T\beta)\,d\widehat\Lambda(\beta,t)$. The target contributions are
\[
\widehat{\phit}_i(\beta)=\int_0^\tau\big\{X_i-\overline X^{w}_{\cL}(\beta,t)\big\}\,\widehat w_i(t)\,d\widehat M_i(\beta,t)+\widehat\phi_i^G(\beta),\qquad i\in\cL,
\]
where $\widehat\phi_i^G(\beta)$ estimates $\phi_i^G$ in \eqref{eq:target-if}. Since $\E\{dM^*(t)\mid T,X\}=G(t\mid X)\,dM^{*,T}(t)$, the expectation in $\phi_i^G$ can be taken over the observed data, which gives the general plug-in
\[
\widehat\phi_i^G(\beta)=-\frac1n\sum_{j\in\cL}\int_0^\tau\big\{X_j-\overline X^{w}_{\cL}(\beta,t)\big\}\,\widehat\chi_i(t,X_j)\,\widehat w_j(t)^2\,d\widehat M_j(\beta,t),
\]
where $\widehat\chi_i$ replaces the unknown quantities in $\chi_i$ by their estimates on $\cL$. For the Cox model of Section~\ref{supp:censoring-examples}, $\widehat\phi_i^G(\beta)$ has a closed form, obtained from \eqref{eq:psi-cox} by replacing $\gamma$, $\Lambda_{C0}$, $s_C^{(r)}$, $I_C$ and $M_i^C$ by their estimates on $\cL$, $e^T$ by $\overline X^w_\cL(\beta,\cdot)$, and the expectations over $(X,T)$ in $\kappa_C$ and $B_C$ by averages over $\cL$, with $dM^{*,T}(t)$ replaced by $\widehat w_j(t)\,d\widehat M_j(\beta,t)$.

\paragraph{Ties and grouped times.}
All risk sets follow the Breslow method for ties, under which a subject whose time equals $t$ is at risk at $t$. Rules that return rounded probabilities or a small set of values produce tied predicted times, and the results hold for any $F_k$ under this method. Tied observed times are handled by the same method in the target score, the censoring estimator and the plug-in contributions, and no ties are broken. When an event and a censoring occur at the same time, the event is treated as observed and the subject remains at risk for censoring at that time. Such ties have probability zero in $[0,\tau)$ when $G(\cdot\mid x)$ is continuous on $[0,\tau]$, as in Condition~\ref{cond:censoring}(a), which is used for the martingale representations of Section~\ref{supp:censoring-examples} and in the proof of Proposition~\ref{prop:gain}. When observed times are recorded on a grid, such as months, $G$ has atoms, and both the continuity of $G$ and this convention are then the usual approximation for grouped measurements of continuous times.

\section{Consistency of the estimated weight and of the variance estimator}
\label{supp:consistency}

Let $\widehat{\phit}_i(\beta)$ denote the plug-in target contribution of Section~\ref{supp:contributions}.

The plug-in contributions estimate population contributions evaluated at $\beta$. Let $\phi_{ki}(\beta)$ be \eqref{eq:aux-if} with $\beta_\tau^*$ replaced by $\beta$, and $\Phi_i(\beta)=(\phi_{1i}(\beta)^\T,\ldots,\phi_{Ki}(\beta)^\T)^\T$. Let $\bar\Lambda(\beta,t)=\int_0^ts^{T,(0)}(\beta,u)^{-1}\,dF_T(u)$, $M_i(\beta,t)=N_i(t)-\int_0^tY_i(u)\exp(X_i^\T\beta)\,d\bar\Lambda(\beta,u)$, and let $M^T(\beta,t)$ be its uncensored counterpart, with $N^T$ and $Y^T(u)$ in place of $N_i$ and $Y_i(u)$. Let
\[
\begin{aligned}
\phit_i(\beta)&=\int_0^\tau\{X_i-e^T(\beta,t)\}\,w_i(t)\,dM_i(\beta,t)+\phi_i^G(\beta),\\
\phi_i^G(\beta)&=-\E\left[\int_0^\tau\frac{\{X-e^T(\beta,t)\}\chi_i(t,X)}{G(t\mid X)}\,dM^T(\beta,t)\,\Big|\,O_i\right].
\end{aligned}
\]
Since $\bar\Lambda(\beta_\tau^*,\cdot)=\Lambda^*$, $\phit_i(\beta_\tau^*)=\phit_i$.

\begin{lemma}
\label{lem:plugin}
Suppose that the conditions of Theorem~\ref{thm:working} hold and that the plug-in censoring terms are uniformly consistent, in the sense that $\max_{i\in\cL}\|\widehat\phi_i^G(\widetilde\beta)-\phi_i^G\|\to0$ in probability whenever $\widetilde\beta\to\beta_\tau^*$ in probability. Let $\widetilde\beta$ be any estimator with $\widetilde\beta\to\beta_\tau^*$ in probability, which may depend on the same data. Then
\[
\max_{i\in\cL\cup\cU}\big\|\widehat\Phi_i(\widetilde\beta)-\Phi_i\big\|\to0,
\qquad
\max_{i\in\cL}\big\|\widehat{\phit}_i(\widetilde\beta)-\phit_i\big\|\to0
\]
in probability. Consequently, $\widehat\Sigma_A\to\Sigma_A$, $\widehat\Gamma\to\Gamma$ and $\widehat W\to W^{\mathrm{opt}}$ in probability.
\end{lemma}

\begin{proof}
Let $B_0$ be a compact neighbourhood of $\beta_\tau^*$, and let $c_0$ denote a constant that does not depend on the subject or on $\beta\in B_0$.

\emph{Uniform convergence of the empirical ingredients.} As in the proof of Lemma~\ref{lem:aux}, the classes $\{I(\Th_k\ge t)\exp(X^\T\beta)X^{\otimes r}:t\le\tau,\ \beta\in B_0\}$ and, by the proof of Lemma~\ref{lem:ipcw-target}, $\{w(t,X)Y(t)\exp(X^\T\beta)X^{\otimes r}:t\le\tau,\ \beta\in B_0\}$ are Glivenko--Cantelli. Since $\max_{i\in\cL}\sup_t|\widehat w_i(t)-w_i(t)|\to0$ in probability by Condition~\ref{cond:censoring}, $S_{k,\cP}^{(r)}\to s_k^{(r)}$ and $S_\cL^{w,(r)}\to s^{T,(r)}$ uniformly on these sets, and the empirical distribution function $\widehat F_{k,\cP}$ of $\Th_k$ on $\cP$ converges uniformly to $F_k$. The functions $s_k^{(0)}$ and $s^{T,(0)}$ are bounded away from zero on these sets, because $\pr(\Th_k\ge\tau)>0$ and $\pr(T\ge\tau)>0$. Therefore $\overline X_{k,\cP}\to e_k$, $\overline X_\cL^w\to e^T$ and $|\cP|^{-1}\sum_{j\in\cP}D_{kj}(\beta)\to\Psi_k^{\mathrm{pred}}(\beta)$ uniformly, and the weighted Breslow estimator $\widehat\Lambda(\beta,t)$ converges to $\bar\Lambda(\beta,t)$ uniformly in $(\beta,t)$, because $n^{-1}\sum_{j\in\cL}\int_0^t\widehat w_j\,dN_j$ converges to $F_T(t)$ uniformly in $t\le\tau$.

\emph{Plug-in and population contributions at the same $\beta$.} In $\widehat\phi_{ki}(\beta)$, the sum over $j$ equals $\int_{[0,\,\Th_{ki}\wedge\tau]}\widehat g_i(\beta,t)\,d\widehat F_{k,\cP}(t)$ with $\widehat g_i(\beta,t)=\exp(X_i^\T\beta)\{X_i-\overline X_{k,\cP}(\beta,t)\}/S_{k,\cP}^{(0)}(\beta,t)$, whereas the last term of $\phi_{ki}(\beta)$ integrates $g_i(\beta,t)=\exp(X_i^\T\beta)\{X_i-e_k(\beta,t)\}/s_k^{(0)}(\beta,t)$ against $F_k$ over the same interval. The integrands differ by at most $c_0$ times the uniform errors above. The functions $s_k^{(r)}(\beta,\cdot)$ are bounded and of bounded variation, each component being a difference of monotone functions, and $s_k^{(0)}$ is bounded away from zero, so $t\mapsto g_i(\beta,t)$ has total variation at most $c_0$ on $[0,\tau]$. Integration by parts then bounds $\sup_u\|\int_{[0,u]}g_i(\beta,t)\,d(\widehat F_{k,\cP}-F_k)(t)\|$ by $c_0\sup_t|\widehat F_{k,\cP}(t)-F_k(t)|$. Together with the uniform convergence of the empirical ingredients, this gives $\sup_{\beta\in B_0}\max_{i\in\cP}\|\widehat\phi_{ki}(\beta)-\phi_{ki}(\beta)\|\to0$ in probability. For the first term of the target contributions, $N_i$ has at most one jump, so the parts integrating against $dN_i$ differ by at most the uniform error of their integrands, which includes $\sup_t|\widehat w_i(t)-w_i(t)|$. The compensator parts differ by the integrand error times the total variation of $\widehat\Lambda$, which is bounded with probability tending to one, plus an integral of a function of total variation at most $c_0$ against $\widehat\Lambda-\bar\Lambda$, which integration by parts bounds by $c_0$ times the corresponding uniform error above. This integrand has bounded variation because $w_i$ is monotone. Hence the first terms of $\widehat{\phit}_i(\beta)$ and $\phit_i(\beta)$ differ by $o_p(1)$, uniformly in $\beta\in B_0$ and $i\in\cL$.

\emph{Continuity in $\beta$.} The deterministic ingredients $e_k$, $s_k^{(0)}$, $\Psi_k^{\mathrm{pred}}$, $e^T$ and $\bar\Lambda$ are continuous in $\beta\in B_0$ uniformly in $t$, and $\exp(X_i^\T\beta)$ is continuous in $\beta$ uniformly over bounded $X_i$. Hence $\max_i\|\Phi_i(\beta)-\Phi_i\|$ and the maximum over $i$ of the difference between the first terms of $\phit_i(\beta)$ and $\phit_i$ are bounded by a deterministic function of $\beta$ that tends to zero as $\beta\to\beta_\tau^*$. Since $\widetilde\beta\in B_0$ with probability tending to one and the bounds for the plug-in contributions are uniform over $B_0$, the first claim and the convergence of the first terms of $\widehat{\phit}_i(\widetilde\beta)$ follow, and the censoring terms converge by assumption.

\emph{Covariances and the weight.} For vectors $u_i$ and $v_i$, $i=1,\ldots,a$, with $\max_i(\|u_i\|+\|v_i\|)\le c_0$, $\|a^{-1}\sum_{i=1}^a(u_iu_i^\T-v_iv_i^\T)\|\le2c_0\max_i\|u_i-v_i\|$, and the same bound holds for centred and cross covariance matrices. All population contributions are bounded, and so are the plug-in contributions with probability tending to one. By the first two claims, $\widehat\Sigma_A$ and $\widehat\Gamma$ therefore differ by $o_p(1)$ from the empirical covariance matrix of $\Phi_i$ over $\cL\cup\cU$ and the empirical cross-covariance matrix of $\Phi_i$ and $\phit_i$ over $\cL$, which converge to $\Sigma_A$ and $\Gamma$ by the law of large numbers. Since $\Sigma_A$ is positive definite, $\widehat\Sigma_A$ is invertible with probability tending to one, and matrix inversion is continuous at $\Sigma_A$. With $m/N\to1-\rho$, $\widehat W\to W^{\mathrm{opt}}$ in probability.
\end{proof}

The additional condition of Lemma~\ref{lem:plugin} holds for the Cox model of Section~\ref{supp:censoring-examples}. The estimates $\widehat\gamma$ and $\widehat\Lambda_{C0}$ and the averages that replace $s_C^{(r)}$, $\kappa_C$ and $B_C$ converge uniformly on $[0,\tau)$, and the integration-by-parts argument above applies to \eqref{eq:psi-cox}, with $\beta\mapsto\kappa_C(\beta,\cdot)$ continuous uniformly in $u$. With $\widehat G$ from this model, Proposition~\ref{prop:consistency-working} of the main text follows from Lemma~\ref{lem:plugin} with $\widetilde\beta=\widehat\beta_\cL$, which is consistent by Section~\ref{supp:identification}, and from Proposition~\ref{prop:variance}.

\begin{proposition}
\label{prop:variance}
Under the conditions of Lemma~\ref{lem:plugin}, let $\widehat\beta$ be the \method{} estimator, either the root or the one-step estimator of Section~\ref{supp:one-step}, and let $\widehat V_\beta$ be the variance estimator \eqref{eq:variance-estimator}. Then $n\widehat V_\beta\to H^{-1}V(W^{\mathrm{opt}})H^{-\T}$ in probability, which is the asymptotic covariance matrix of $\sqrt n(\widehat\beta-\beta_\tau^*)$. Hence, for every coefficient whose asymptotic variance is positive, the Wald interval $\widehat\beta_j\pm z_{1-\alpha/2}(\widehat V_\beta)_{jj}^{1/2}$ has asymptotic coverage $1-\alpha$.
\end{proposition}

\begin{proof}
By Theorem~\ref{thm:working}(iii), with Lemma~\ref{lem:plugin} for the consistency of $\widehat W$, $\sqrt n(\widehat\beta-\beta_\tau^*)\to N\{0,H^{-1}V(W^{\mathrm{opt}})H^{-\T}\}$ in distribution, and the one-step estimator has the same limit by Lemma~\ref{lem:one-step}. In particular $\widehat\beta\to\beta_\tau^*$ in probability, so Lemma~\ref{lem:plugin} applies with $\widetilde\beta=\widehat\beta$. Let $\zeta_{L,i}=\phit_i-W^{\mathrm{opt}\T}\Phi_i$ and $\zeta_{U,i}=W^{\mathrm{opt}\T}\Phi_i$, and let $\widehat\zeta_{L,i}=\widehat{\phit}_i(\widehat\beta)-\widehat W^\T\widehat\Phi_i(\widehat\beta)$ and $\widehat\zeta_{U,i}=\widehat W^\T\widehat\Phi_i(\widehat\beta)$ be the vectors whose empirical covariance matrices are $\widehat V_\cL$ and $\widehat V_\cU$. Then
\[
\begin{aligned}
\max_{i\in\cL}\|\widehat\zeta_{L,i}-\zeta_{L,i}\|\le{}&\max_{i\in\cL}\|\widehat{\phit}_i(\widehat\beta)-\phit_i\|+\|\widehat W-W^{\mathrm{opt}}\|\max_{i\in\cL}\|\widehat\Phi_i(\widehat\beta)\|\\
&+\|W^{\mathrm{opt}}\|\max_{i\in\cL}\|\widehat\Phi_i(\widehat\beta)-\Phi_i\|\to0
\end{aligned}
\]
in probability, and similarly $\max_{i\in\cU}\|\widehat\zeta_{U,i}-\zeta_{U,i}\|\to0$. By the last step of the proof of Lemma~\ref{lem:plugin} and the law of large numbers, $\widehat V_\cL\to\Var(\phit-W^{\mathrm{opt}\T}\Phi)$ and $\widehat V_\cU\to W^{\mathrm{opt}\T}\Sigma_AW^{\mathrm{opt}}$ in probability. Since $n/m\to\rho/(1-\rho)$,
\[
\widehat V_\cL+\frac nm\widehat V_\cU\to\Sigma_T-\Gamma^\T W^{\mathrm{opt}}-W^{\mathrm{opt}\T}\Gamma+\Big(1+\frac{\rho}{1-\rho}\Big)W^{\mathrm{opt}\T}\Sigma_AW^{\mathrm{opt}}=V(W^{\mathrm{opt}}).
\]
The matrix $\widehat H$ is the derivative of the target score at $\widehat\beta$. It converges to $H$ in probability by the uniform convergence of the derivative near $\beta_\tau^*$, shown in Lemma~\ref{lem:ipcw-target}, together with the continuity of its limit. The convergence of $n\widehat V_\beta$ follows from the continuous mapping theorem, and the coverage statement from Slutsky's lemma.
\end{proof}

\section{One-step estimator}
\label{supp:one-step}

The simulations and the data analysis compute \method{} by a single Newton step from the labelled-only estimator. Unlike the root, this update is uniquely defined, because the augmented equation is not the gradient of a concave function and can have several roots. Solving the equation directly gives nearly identical results at $n=500$ and in the data analysis, whereas at $n=200$ a few replicates reach roots far from the labelled-only estimator. With $H$ and $V(W)$ as in Section~\ref{subsec:theory-working} of the main text, let $\widetilde\beta=\widehat\beta_\cL$ be the labelled-only estimator, let $\widehat H_\cL=\widehat H(\widehat\beta_\cL)$ be the derivative of the target score at $\widetilde\beta$, and let $U_n^{\mathrm{aug}}(\beta;W)$ denote the augmented estimating function \eqref{eq:augmented-score}. The one-step estimator is
\[
\widehat\beta^{\,\mathrm{os}}=\widetilde\beta-\widehat H_\cL^{-1}U_n^{\mathrm{aug}}(\widetilde\beta;\widehat W).
\]
The Newton matrix $\widehat H_\cL$ omits the derivative of the auxiliary difference, which is a difference of two estimates of the same limit. One-step estimators of this kind go back to \citet{bickel1975one}.

\begin{lemma}
\label{lem:one-step}
Under the conditions of Lemma~\ref{lem:plugin},
\[
\sqrt n\big(\widehat\beta^{\,\mathrm{os}}-\beta_\tau^*\big)=-H^{-1}\sqrt n\,U_n^{\mathrm{aug}}(\beta_\tau^*;W^{\mathrm{opt}})+o_p(1).
\]
Hence $\sqrt n(\widehat\beta^{\,\mathrm{os}}-\beta_\tau^*)\to N\{0,H^{-1}V(W^{\mathrm{opt}})H^{-\T}\}$ in distribution, and $\sqrt n\{\widehat\beta^{\,\mathrm{os}}-\widehat\beta(\widehat W)\}\to0$ in probability.
\end{lemma}

\begin{proof}
We apply Theorem~5.45 of \citet{vandervaart1998asymptotic} to $\Psi_n(\beta)=U_n^{\mathrm{aug}}(\beta;\widehat W)$, with limiting derivative $H$ and Newton matrix $\widehat H_\cL$. That theorem requires a $\sqrt n$-consistent starting value, a Newton matrix that converges in probability to $H$, convergence in distribution of $\sqrt n\,\Psi_n(\beta_\tau^*)$, and the local linearity condition (5.44) of \citet{vandervaart1998asymptotic}. It does not require the Newton matrix to be the derivative of $\Psi_n$.

\emph{Starting value.} By Lemma~\ref{lem:identification}, $\widetilde\beta\to\beta_\tau^*$ in probability. By Theorem~\ref{thm:working}(i) with $W=0$, with probability tending to one the target score has a unique root in a neighbourhood of $\beta_\tau^*$, and this root is $\sqrt n$-consistent. A consistent root lies in that neighbourhood with probability tending to one, so $\widetilde\beta$ coincides with it and is $\sqrt n$-consistent.

\emph{Newton matrix.} By Lemma~\ref{lem:ipcw-target}, the derivative of the target score converges to the continuous function $H(\beta)$ uniformly on a neighbourhood $B_0$ of $\beta_\tau^*$. Since $\widetilde\beta\to\beta_\tau^*$, $\widehat H_\cL\to H$ in probability, and $\widehat H_\cL$ is invertible with probability tending to one.

\emph{Score at the estimand.} By the last step of the proof of Theorem~\ref{thm:working} and Lemma~\ref{lem:plugin}, $\sqrt n\,U_n^{\mathrm{aug}}(\beta_\tau^*;\widehat W)=\sqrt n\,U_n^{\mathrm{aug}}(\beta_\tau^*;W^{\mathrm{opt}})+o_p(1)$, which converges in distribution to $N\{0,V(W^{\mathrm{opt}})\}$.

\emph{Local linearity.} The derivative of $U_n^{\mathrm{aug}}(\cdot\,;\widehat W)$ is the derivative of the target score plus $\widehat W^\T$ times the derivative of the auxiliary difference. The first converges to $H(\beta)$ uniformly on $B_0$, and the second is $o_p(1)$ uniformly on $B_0$ by Lemma~\ref{lem:aux}, because $\widehat W=O_p(1)$. A mean-value expansion of each component gives $U_n^{\mathrm{aug}}(\beta;\widehat W)-U_n^{\mathrm{aug}}(\beta_\tau^*;\widehat W)=\bar U_n(\beta)(\beta-\beta_\tau^*)$, where the rows of $\bar U_n(\beta)$ are rows of the derivative at points between $\beta$ and $\beta_\tau^*$. For every $M$, the continuity of $H$ at $\beta_\tau^*$ then gives $\sup_{\sqrt n\|\beta-\beta_\tau^*\|<M}\|\bar U_n(\beta)-H\|\to0$ in probability, which implies (5.44) with limiting derivative $H$.

Theorem~5.45 of \citet{vandervaart1998asymptotic} now gives $\sqrt n(\widehat\beta^{\,\mathrm{os}}-\beta_\tau^*)=-H^{-1}\sqrt n\,U_n^{\mathrm{aug}}(\beta_\tau^*;\widehat W)+o_p(1)$, and the first display follows from the score step. The root $\widehat\beta(\widehat W)$ has the same expansion by the proof of Theorem~\ref{thm:working}, which gives the last claim.
\end{proof}

Any fixed number of further Newton steps from $\widehat\beta^{\,\mathrm{os}}$ gives the same first-order expansion, by the same argument.

Algorithm~\ref{alg:aicox} lists the computation used in the simulations and the data analysis.

\begin{algo}
\label{alg:aicox}
Computation of \method{}.
\begin{tabbing}
\qquad \enspace Input: $(X_i,\Tt_i,\Delta_i,\Th_{1i},\ldots,\Th_{Ki})$ for $i\in\cL$, $(X_i,\Th_{1i},\ldots,\Th_{Ki})$ for $i\in\cU$, and the horizon $\tau$\\[5pt]
\qquad \enspace 1. Compute $\widehat G$ on $\cL$ by a Cox model for the censoring time given $X$ (Section~\ref{supp:censoring-examples}),\\[5pt]
\qquad \qquad and solve $U_\cL(\beta)=0$ for $\widehat\beta_\cL$\\[5pt]
\qquad \enspace 2. At $\beta=\widehat\beta_\cL$, compute $\widehat\Phi_i$ for $i\in\cL\cup\cU$ and $\widehat{\phit}_i$ for $i\in\cL$ (Section~\ref{supp:contributions})\\[5pt]
\qquad \enspace 3. Set $\widehat W=(m/N)\widehat\Sigma_A^{-1}\widehat\Gamma$, where $\widehat\Sigma_A$ is the covariance of $\widehat\Phi_i$ over $\cL\cup\cU$\\[5pt]
\qquad \qquad and $\widehat\Gamma$ the cross-covariance of $\widehat\Phi_i$ and $\widehat{\phit}_i$ over $\cL$\\[5pt]
\qquad \enspace 4. Compute $U_{k,\cL}^{\mathrm{pred}}$ and $U_{k,\cU}^{\mathrm{pred}}$ at $\widehat\beta_\cL$, and set\\[5pt]
\qquad \qquad $\widehat\beta=\widehat\beta_\cL-\widehat H(\widehat\beta_\cL)^{-1}\widehat W^\T\{U_\cU^{\mathrm{pred}}(\widehat\beta_\cL)-U_\cL^{\mathrm{pred}}(\widehat\beta_\cL)\}$\\[5pt]
\qquad \enspace 5. At $\beta=\widehat\beta$, recompute $\widehat\Phi_i$ and $\widehat{\phit}_i$, keep $\widehat W$, and let $\widehat V_\cL$ and $\widehat V_\cU$ be the covariances\\[5pt]
\qquad \qquad of $\widehat{\phit}_i-\widehat W^\T\widehat\Phi_i$ over $\cL$ and of $\widehat W^\T\widehat\Phi_i$ over $\cU$\\[5pt]
\qquad \enspace 6. Set $\widehat V_\beta=n^{-1}\widehat H(\widehat\beta)^{-1}(\widehat V_\cL+n\widehat V_\cU/m)\widehat H(\widehat\beta)^{-\T}$\\[5pt]
\qquad \enspace Output: $\widehat\beta$ and the Wald intervals $\widehat\beta_j\pm z_{1-\alpha/2}(\widehat V_\beta)_{jj}^{1/2}$
\end{tabbing}
\end{algo}
Step~4 uses $U_\cL(\widehat\beta_\cL)=0$, so that $U_n^{\mathrm{aug}}(\widehat\beta_\cL;\widehat W)$ reduces to the weighted auxiliary difference.

\section{Additional simulation results}
\label{supp:simulation}

Table~\ref{tab:sim-estimand} compares $\beta_\tau^*$ with the ordinary partial-likelihood limit with unlimited follow-up at censoring rates of $0\%$, $25\%$ and $50\%$ in Settings 1--4 of the main text, computed from the same reference samples. In Setting~1, where the working Cox model is correctly specified, the partial-likelihood limit equals $\beta_\tau^*=\beta$ at every censoring rate. In Settings 2--4 it changes with the censoring rate, as described in Section~\ref{subsec:estimand-working} of the main text, and differs from $\beta_\tau^*$ even without censoring, because it also uses follow-up beyond $\tau$. In Setting~2, the limit for the $X_1$ coefficient moves from $-0.31$ without censoring to $0.17$ with $50\%$ censoring, and so changes sign, because heavier censoring gives more weight to early events, when the effect is positive. Two studies of this population with different censoring would therefore estimate different quantities by partial likelihood, whereas $\beta_\tau^*$ is the same.

\begin{table}[!htbp]
\tbl{Ordinary partial-likelihood limits with unlimited follow-up by censoring rate, and the uncensored Cox projection $\beta_\tau^*$ over $[0,\tau]$}{%
\begin{tabular}{@{}llrrrr@{}}
\toprule
& & \multicolumn{3}{c}{Partial-likelihood limit, censoring rate} & \\
\cmidrule(lr){3-5}
Setting & Coefficient & $0\%$ & $25\%$ & $50\%$ & $\beta_\tau^*$ \\
\midrule
1 & $X_1$ & $1.00$ & $1.00$ & $1.00$ & $1.00$ \\
& $X_2$ & $0.50$ & $0.50$ & $0.50$ & $0.50$ \\
2 & $X_1$ & $-0.31$ & $-0.14$ & $0.17$ & $0.29$ \\
& $X_2$ & $0.47$ & $0.48$ & $0.49$ & $0.50$ \\
3 & $X_1$ & $0.36$ & $0.41$ & $0.46$ & $0.47$ \\
& $X_2$ & $0.18$ & $0.20$ & $0.23$ & $0.24$ \\
4 & $X_1$ & $0.55$ & $0.54$ & $0.54$ & $0.52$ \\
& $X_2$ & $0.26$ & $0.29$ & $0.35$ & $0.34$ \\
\bottomrule
\end{tabular}}
\label{tab:sim-estimand}
\begin{tabnote}
The projection $\beta_\tau^*$ is the partial-likelihood limit when follow-up ends at $\tau$ without other censoring.
\end{tabnote}
\end{table}

\begin{figure}[!htbp]
\centering
\includegraphics[width=\textwidth]{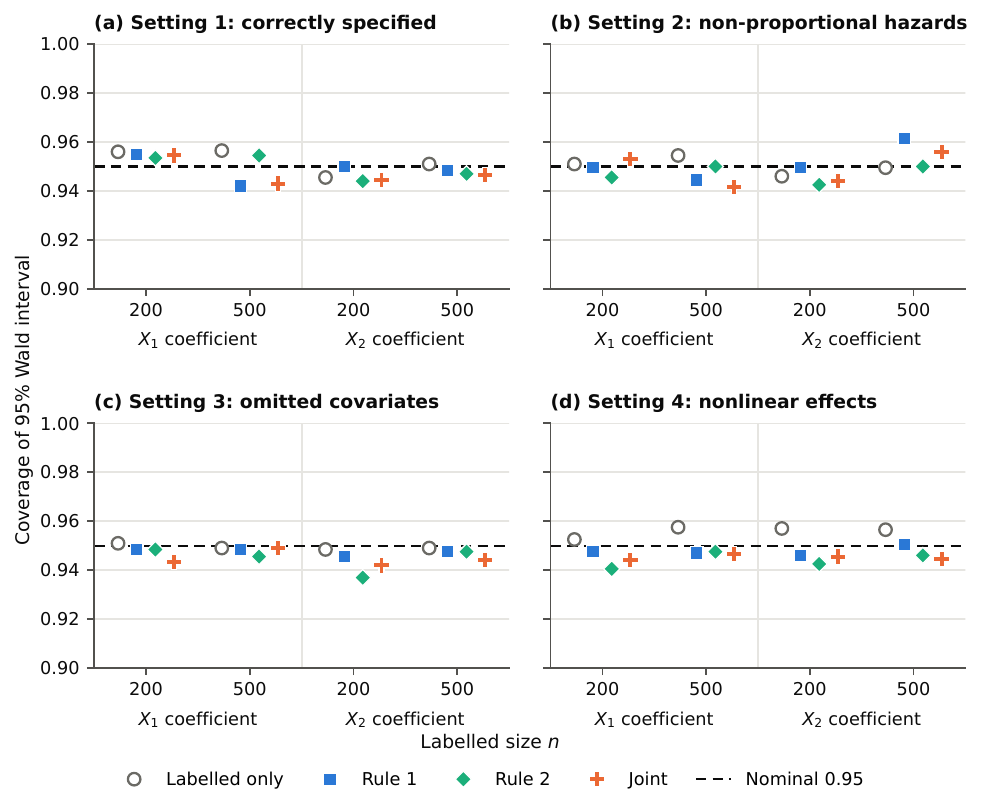}
\caption{Coverage of $95\%$ Wald intervals for both components of $\beta_\tau^*$ in Settings 1--4, with $n=200$ and $500$, $m=3{,}000$ and $25\%$ censoring. Symbols give the labelled-only estimator (hollow circles) and \method{} with rule 1 (blue squares), rule 2 (green diamonds) or both rules jointly (orange plus signs). Rules 1 and 2 are Cox models fitted on $(X,Z_1)$ and $(X,Z_2)$ in Settings 1--3 and on $(X,X_2^2)$ and $(X,X_1X_2)$ in Setting 4. The dashed line marks the nominal level $0.95$.}
\label{fig:sim-coverage-both}
\end{figure}

\begin{figure}[!htbp]
\centering
\includegraphics[width=\textwidth]{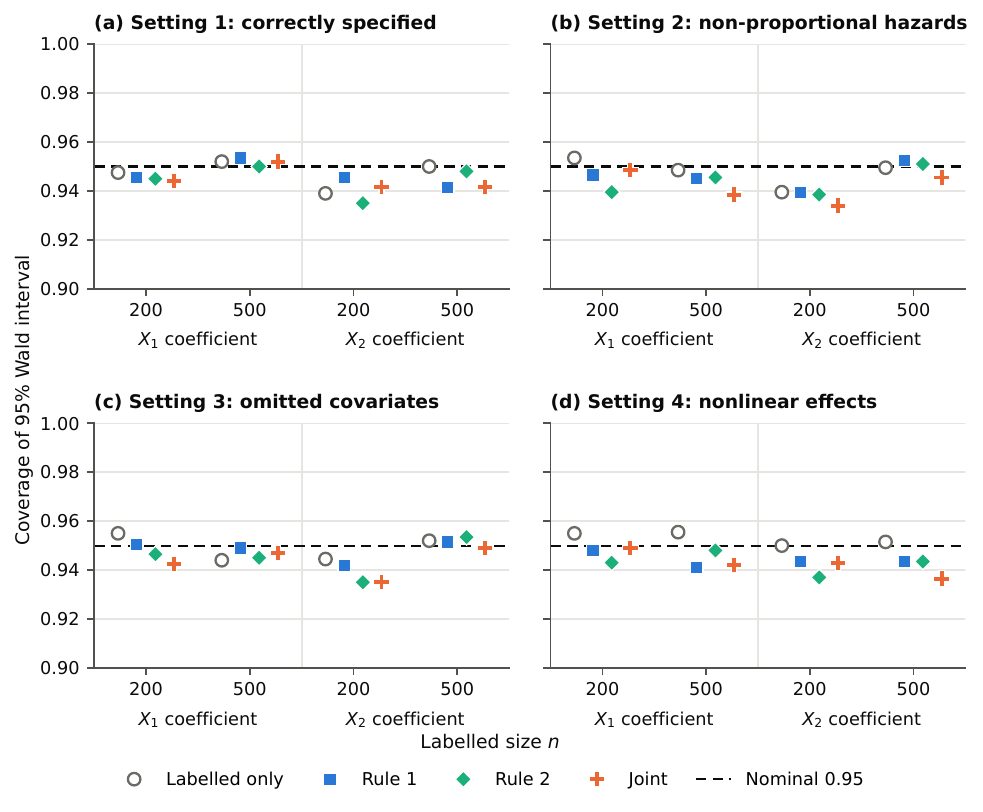}
\caption{Coverage of $95\%$ Wald intervals for both components of $\beta_\tau^*$ in Settings 1--4, with $n=200$ and $500$, $m=3{,}000$ and $50\%$ censoring. Symbols give the labelled-only estimator (hollow circles) and \method{} with rule 1 (blue squares), rule 2 (green diamonds) or both rules jointly (orange plus signs). Rules 1 and 2 are Cox models fitted on $(X,Z_1)$ and $(X,Z_2)$ in Settings 1--3 and on $(X,X_2^2)$ and $(X,X_1X_2)$ in Setting 4. The dashed line marks the nominal level $0.95$.}
\label{fig:sim-coverage-50}
\end{figure}

Table~\ref{tab:sim-mse-full} gives the mean squared error ratio of the labelled-only IPCW estimator to \method{} for both coefficients, both censoring rates and every version of \method{} in Settings 1--4. Figures~\ref{fig:sim-coverage-both} and~\ref{fig:sim-coverage-50} show the coverage for both coefficients with $25\%$ and $50\%$ censoring. With $n=500$ and $m=3{,}000$, coverage ranges from $0.942$ to $0.962$ for \method{} and from $0.949$ to $0.958$ for the labelled-only estimator with $25\%$ censoring, and from $0.937$ to $0.954$ for \method{} and from $0.944$ to $0.956$ for the labelled-only estimator with $50\%$ censoring. With $50\%$ censoring and $n=500$, $m=3{,}000$, the ratio of the mean estimated standard error to the empirical standard deviation lies between $0.97$ and $1.01$, and the largest absolute bias is $0.16$ empirical standard deviations.

\begin{table}[!htbp]
\tbl{Mean squared error ratio of the labelled-only estimator to \method{}, computed around $\beta_\tau^*$}{%
\begin{tabular}{@{}lllrrrrrrrr@{}}
\toprule
& & & \multicolumn{4}{c}{$25\%$ censoring} & \multicolumn{4}{c}{$50\%$ censoring} \\
\cmidrule(lr){4-7}\cmidrule(l){8-11}
& & & \multicolumn{2}{c}{$n=200$} & \multicolumn{2}{c}{$n=500$} & \multicolumn{2}{c}{$n=200$} & \multicolumn{2}{c}{$n=500$} \\
\cmidrule(lr){4-5}\cmidrule(lr){6-7}\cmidrule(lr){8-9}\cmidrule(l){10-11}
Setting & Rule & Coef. & $m{=}1000$ & $3000$ & $1000$ & $3000$ & $1000$ & $3000$ & $1000$ & $3000$ \\
\midrule
1 & 1 & $X_1$ & 1.98 & 2.25 & 1.64 & 2.03 & 1.64 & 1.78 & 1.45 & 1.66 \\
 &  & $X_2$ & 1.89 & 2.12 & 1.69 & 2.07 & 1.64 & 1.76 & 1.52 & 1.73 \\
 & 2 & $X_1$ & 0.99 & 0.99 & 0.99 & 0.99 & 0.99 & 0.99 & 0.99 & 0.99 \\
 &  & $X_2$ & 0.98 & 0.98 & 0.99 & 0.99 & 0.99 & 0.98 & 0.99 & 0.99 \\
 & Joint & $X_1$ & 1.96 & 2.20 & 1.63 & 2.00 & 1.62 & 1.74 & 1.44 & 1.64 \\
 &  & $X_2$ & 1.82 & 2.02 & 1.68 & 2.05 & 1.60 & 1.70 & 1.51 & 1.71 \\
\midrule
2 & 1 & $X_1$ & 2.52 & 3.08 & 1.94 & 2.59 & 2.00 & 2.25 & 1.68 & 2.03 \\
 &  & $X_2$ & 2.49 & 3.00 & 1.94 & 2.75 & 2.01 & 2.24 & 1.67 & 2.10 \\
 & 2 & $X_1$ & 1.73 & 1.86 & 1.50 & 1.73 & 1.55 & 1.63 & 1.37 & 1.52 \\
 &  & $X_2$ & 1.70 & 1.84 & 1.47 & 1.72 & 1.52 & 1.60 & 1.37 & 1.53 \\
 & Joint & $X_1$ & 2.64 & 3.23 & 2.01 & 2.74 & 2.07 & 2.33 & 1.72 & 2.10 \\
 &  & $X_2$ & 2.37 & 2.80 & 1.97 & 2.77 & 1.93 & 2.13 & 1.69 & 2.10 \\
\midrule
3 & 1 & $X_1$ & 1.43 & 1.53 & 1.39 & 1.57 & 1.36 & 1.44 & 1.30 & 1.45 \\
 &  & $X_2$ & 1.48 & 1.58 & 1.36 & 1.49 & 1.40 & 1.48 & 1.31 & 1.42 \\
 & 2 & $X_1$ & 1.06 & 1.07 & 1.06 & 1.07 & 1.05 & 1.05 & 1.06 & 1.06 \\
 &  & $X_2$ & 1.02 & 1.03 & 1.03 & 1.06 & 1.02 & 1.03 & 1.03 & 1.05 \\
 & Joint & $X_1$ & 1.53 & 1.66 & 1.49 & 1.71 & 1.43 & 1.52 & 1.38 & 1.55 \\
 &  & $X_2$ & 1.51 & 1.62 & 1.40 & 1.57 & 1.42 & 1.51 & 1.34 & 1.48 \\
\midrule
4 & 1 & $X_1$ & 1.60 & 1.73 & 1.40 & 1.60 & 1.49 & 1.58 & 1.33 & 1.46 \\
 &  & $X_2$ & 1.81 & 1.99 & 1.55 & 1.86 & 1.69 & 1.81 & 1.48 & 1.71 \\
 & 2 & $X_1$ & 1.30 & 1.33 & 1.26 & 1.35 & 1.25 & 1.28 & 1.22 & 1.29 \\
 &  & $X_2$ & 1.37 & 1.43 & 1.30 & 1.40 & 1.33 & 1.37 & 1.26 & 1.35 \\
 & Joint & $X_1$ & 1.74 & 1.90 & 1.50 & 1.76 & 1.59 & 1.69 & 1.40 & 1.57 \\
 &  & $X_2$ & 2.07 & 2.37 & 1.70 & 2.15 & 1.89 & 2.09 & 1.59 & 1.92 \\
\bottomrule
\end{tabular}}
\label{tab:sim-mse-full}
\begin{tabnote}
Rules 1 and 2 use $(X,Z_1)$ and $(X,Z_2)$ in Settings 1--3 and $(X,X_2^2)$ and $(X,X_1X_2)$ in Setting 4, and the joint estimator combines them. Values above $1$ favour \method{}. Monte Carlo standard errors are at most $0.12$, and at most $4\%$ of the corresponding ratio. Coef., coefficient.
\end{tabnote}
\end{table}

\clearpage
\section{Language-model prompts and auxiliary event times}
\label{supp:llm-times}

Each participant is described in a separate request, which consists of the system prompt below and a user message listing the participant's characteristics. Both models, with OpenRouter identifiers \texttt{openai/gpt-6-luna} and \texttt{openai/gpt-4.1-nano}, were queried in October and November 2026, with temperature $0$, no reasoning and at most $300$ output tokens. All responses could be parsed, and none had probabilities that decreased across horizons. The system prompt is as follows, with line breaks in the response format added for display.
{\small
\begin{verbatim}
You are an experienced clinical epidemiologist. You will be given the
baseline characteristics of one adult, aged 40 to 79, who took part in
the US National Health and Nutrition Examination Survey, an examination
survey of the US population. The measurements were taken at the survey
examination.

Using your medical knowledge, estimate for this person:
1. the probability of death from any cause within 2, 4, 6, 8 and 12
   years after the examination; the probabilities are cumulative, so
   they cannot decrease from one horizon to the next, and
2. the median remaining survival time, in years after the examination.

Base the estimates on the characteristics given; values marked "not
available" were not recorded. Do not ask questions and do not use tools.

Respond with a single JSON object and nothing else, of the form
{"p_death_2y": <number between 0 and 1>,
 "p_death_4y": <number between 0 and 1>,
 "p_death_6y": <number between 0 and 1>,
 "p_death_8y": <number between 0 and 1>,
 "p_death_12y": <number between 0 and 1>,
 "median_survival_years": <positive number>}
\end{verbatim}
}
The user message lists the target covariates and the additional information in a fixed order. For a fictitious participant it reads as follows.
{\small
\begin{verbatim}
Characteristics of the person:
- Age: 63 years
- Sex: male
- Race and ethnicity: Non-Hispanic white
- Education: some college or associate degree
- Marital status: married
- Family income-to-poverty ratio: 2.85
- Smoking: former smoker
- Alcohol: 2 drinks per drinking day, past year
- Self-rated general health: good
- Diabetes: no
- Taking medication for high blood pressure: yes
- Taking medication for high cholesterol: no
- Taking insulin: no
- Taking pills for diabetes: no
- Ever told had congestive heart failure: no
- Ever told had coronary heart disease: no
- Ever told had a heart attack: no
- Ever told had a stroke: no
- Ever told had cancer or a malignancy: no
- Body mass index: 29.4 kg/m2
- Systolic blood pressure: 138 mmHg
- Total cholesterol: 212 mg/dL
- HDL cholesterol: 44 mg/dL
- Glycated hemoglobin (HbA1c): 5.8 %
- Serum creatinine: 1.02 mg/dL
- Serum albumin: 4.2 g/dL
- White blood cell count: 7.1 thousand cells per microliter
- Lymphocytes: 28.5 % of white blood cells
- Mean cell volume: 90.3 fL
- Serum glucose: 104 mg/dL
- Alkaline phosphatase: 71 U/L
\end{verbatim}
}
For the surrogate rules of Section~\ref{subsec:data-design} of the main text, which use GPT-6 Luna, the sentence beginning ``Base the estimates'' is replaced by ``The record may include the follow-up observed after the examination; use it. Base the estimates on the information given;'', and the user message ends with the surrogate time $T^{\dagger}$ and the event indicator, as in the following examples for a participant alive at the end of follow-up and for one who died. These rules were queried in December 2026 with the same settings. All responses could be parsed, and $4$, $4$ and $1$ of the $27{,}396$ responses for $\sigma=1$, $5$ and $10$ had probabilities that decreased across horizons, which the running minimum below makes monotone.
{\small
\begin{verbatim}
Follow-up observed after the examination:
- Alive at the end of follow-up, 12.6 years after the examination.

Follow-up observed after the examination:
- Died from any cause 3.4 years after the examination.
\end{verbatim}
}

For the time conversion, we clip the event probabilities to $[10^{-4},1-10^{-4}]$, take the running minimum of the log survival values at the prediction horizons, and interpolate linearly on the log survival scale starting at $S(0)=1$. For each prediction rule, we choose a threshold $c$ from the midpoints between successive distinct predicted event probabilities at $\tau$ in the analysis pool. The selected threshold makes the proportion of probabilities exceeding $c$ closest to their mean. The probability at $\tau=10$ is obtained by interpolation between years $8$ and $12$. The auxiliary event time is the first time the survival curve reaches $1-c$. If the curve does not reach that level by the last prediction horizon, we extrapolate using the constant hazard implied by survival at that horizon and cap the extrapolated time at $100$ years. Threshold selection uses only the predicted probabilities, and the same auxiliary times are used across all random partitions.

\end{document}